\documentclass[12pt,journal,onecolumn,draftclsnofoot,letterpaper]{IEEEtran}
\usepackage{amsmath,amssymb,amsthm,booktabs,array,xcolor}
\usepackage{xr-hyper}
\usepackage[colorlinks=true,allcolors=blue,bookmarksnumbered=true]{hyperref}
\hypersetup{pdftitle={Rank-Metric Decoding with Incorrect Local Decoder Outputs},pdfauthor={Chuangqiang Hu and Guorui Ma}}
\newtheorem{maintheorem}{Theorem}

\newtheorem{theorem}{Theorem}[section]

\newtheorem{lemma}[theorem]{Lemma}
\newtheorem{corollary}[theorem]{Corollary}
\theoremstyle{definition}
\newtheorem{definition}[theorem]{Definition}

\newtheorem{example}[theorem]{Example}

\newcommand{\qbin}[2]{\genfrac{[}{]}{0pt}{}{#1}{#2}_q}
\newcommand{\rk}{\operatorname{rk}_q}
\newcommand{\ev}{\operatorname{ev}}
\newcommand{\Gab}{\operatorname{Gab}}
\newcommand{\Hom}{\operatorname{Hom}}
\newcommand{\amb}{T_{\mathrm{pair}}}
\newcommand{\Rad}[1]{R_{#1}^{\mathrm{proj}}}
\newcommand{\Ic}{\mathcal I}
\newcommand{\Err}{\mathcal E}
\newcommand{\RR}{\mathcal R}
\newcommand{\llist}{\mathcal L}
\newcommand{\PR}{\mathsf{Proj}}
\newcommand{\SH}{\mathsf{Short}}
\renewcommand{\theenumi}{\roman{enumi}}
\renewcommand{\labelenumi}{(\theenumi)}
\newcommand{\LL}{\mathbb L}
\newcommand{\xb}{\mathbf x}
\newcommand{\rb}{\mathbf r}
\newcommand{\rmap}{\mathsf R}
\newcommand{\Tr}{\operatorname{Tr}}
\newcommand{\ObsList}{\mathcal A_{T,H}}
\newcommand{\ObsFixed}{\mathcal A_{T,3}}
\newcommand{\ObsGap}{\amb(\RR_0,3)}
\newcommand{\Comp}{\mathcal Y}
\newcommand{\Unif}{T_{\mathrm{unif}}}
\newcommand{\pairset}{\mathcal A_{15h,3}(\RR_0)}
\newcommand{\ncalls}{n_{\mathrm{call}}}
\newcommand{\tim}{\mathsf{time}}

\title{Rank-Metric Decoding with Incorrect\\ Local Decoder Outputs}
\author{Xiaofeng Chen and Chuangqiang~Hu and Guorui~Ma%
\thanks{\raggedright C. Hu is with the School of Mathematics, Sun Yat-sen University, Guangzhou 510275, China (e-mail:huchq5@mail.sysu.edu.cn).}%

\thanks{\raggedright X. Chen is with the School of Mathematics, Sun Yat-sen University, Guangzhou 510275, China (e-mail: chenxf228@mail2.sysu.edu.cn).}%
\thanks{G. Ma is with the Shanghai Institute for Mathematics and Interdisciplinary Sciences (SIMIS) and the Research Institute of Intelligent Complex Systems, Fudan University, Shanghai 200433, China (e-mail: mgr18@tsinghua.org.cn). Guorui Ma is the corresponding author.}
}

\begin{document}
\maketitle
\begin{abstract}
We determine how many projections suffice for rank-metric list decoding when some local decoder outputs are incorrect. At least $H$ outputs agree with the transmitted word, but their indices are unknown. For each set of $H$ retained blocks, we form the span of the local residual entries. If any two such spans intersect in dimension at least $a$, the uniform decoding radius is at least $\lfloor(d-1+a)/2\rfloor$ for minimum rank distance $d$. We give conditions for equality, including for nonlinear codes. For each prime power $q$ and positive integer $h$, we fix six received blocks of a length-$66h$ code with $H=3$. Four preselected projections recover the complete list through rank $\lfloor31h/2\rfloor$ by bounded-distance Gabidulin decoding. For $\lfloor31h/2\rfloor<T\leqslant16h$, the minimum number is $(3+O(q^{-1}))q^{(2T-31h)(66h-T)}$ as $q$ grows, uniformly in $h,T$. At rank $15h$, the optimal worst-case counts are two projections and four single-block shortenings. With a first kernel independent of the remaining symbols, adaptive projection has optimal worst-case expected cost $5/4$. In five batches of 30 constructed inputs, projection used 31 calls against 46. It reduced mean online time by 12.2--16.6\% relative to one call-minimizing shortening order. Shortening was faster on all 100 inputs with equal call counts. Projection was faster on the other 50.
\end{abstract}

\section{Introduction}\label{sec:intro}
How many bounded-distance decoding calls suffice when some local decoder outputs are incorrect? Shortening on a wrong output excludes the transmitted word. The corresponding local residual can still have all its entries in the global error space. A quotient by their span then reduces the error rank.

Throughout, $F=\mathbb F_q$ is the base field and $E=\mathbb F_{q^M}$ is the symbol field. Spans and dimensions are over $F$ unless another field is indicated. For a tuple $z$ in an $F$-vector space, $\langle z\rangle$ is the span of its entries and $\rk z=\dim\langle z\rangle$. This convention includes tuples in quotient spaces. We use $\min\varnothing=+\infty$ and $\max\varnothing=-\infty$.

A code $C\subseteq E^n$ with at least two words has minimum rank distance $d=d_{\min}(C)=\min_{c,c'\in C,\,c\ne c'}\rk(c-c')$ and unique decoding radius $\tau=\lfloor(d-1)/2\rfloor$ from distance alone. The coordinates $[n]=\{1,\ldots,n\}$ are partitioned into $\ell$ blocks $\Gamma_i$ of size $R$. For $J\subseteq[\ell]$, $\Gamma_J=\bigcup_{i\in J}\Gamma_i$. The rank of block $i$ of a word $z$ is $\rk(z|_{\Gamma_i})$.

For a nonnegative integer $u$, each restriction $C_i=C|_{\Gamma_i}$ lies in a local code $D_i\subseteq E^R$ of minimum rank distance at least $2u+1$. The decoder $\mathcal D_i$ returns the unique word of $D_i$ within rank distance $u$, or $\bot$ if none exists.

For $y\in E^n$, the local decoders return codewords on the blocks indexed by $P_{\rm dec}(y)=\{i\in[\ell]:\mathcal D_i(y|_{\Gamma_i})\ne\bot\}$. The receiver retains a nonempty set $P\subseteq P_{\rm dec}(y)$ of size $p$. The retained symbols form the tuple $\rb=y|_{\Gamma_P}$. For $i\in P$ we write $\rb_i=\rb|_{\Gamma_i}$ and $\widehat c_i=\mathcal D_i(\rb_i)$. The observation is $\RR=(P,\rb,(\widehat c_i)_{i\in P})$. For $c\in C$, the indices on which the outputs agree with $c$ form the set
\begin{equation}\label{eq:agreements}
 \Ic_{\RR}(c)=\{i\in P:\widehat c_i=c|_{\Gamma_i}\}
       =\{i\in P:\rk((y-c)|_{\Gamma_i})\leqslant u\}.
\end{equation}
The second equality follows from the local distance. For any $c\in C$ we write $t_c=\rk(y-c)$ and $\Ic(c)=\Ic_{\RR}(c)$. The receiver knows integer bounds $T\geqslant0$ and $1\leqslant H\leqslant p$. The transmitted word satisfies $t_c\leqslant T$ and $|\Ic(c)|\geqslant H$. Its agreement set is unknown.

The residual $\rb_i-\widehat c_i$ spans $A_i=\langle\rb_i-\widehat c_i\rangle$. We set $A_J=\sum_{i\in J}A_i$ and $a_J=\dim A_J$ for $J\subseteq P$, including $A_\varnothing=\{0\}$. For the error space $\Err_c=\langle y-c\rangle$ we have $A_J\subseteq\Err_c$ whenever $J\subseteq\Ic(c)$. For fixed $(y,c)$ we write $\Err,t$ for $\Err_c,t_c$.

Even disjoint correct index sets can yield intersecting error spaces. For $1\leqslant H\leqslant p$, we write $\nu_H=\nu_H(\RR)$ and define
\begin{equation}\label{eq:nu}
 \nu_H=\min_{\substack{J,J'\subseteq P\\|J|=|J'|=H}}\dim(A_J\cap A_{J'}).
\end{equation}
Here $J=J'$ is allowed. Theorems~\ref{thm:observed} and~\ref{thm:trials} give the following result.
\begin{maintheorem}\label{thm:introA}
The local codes satisfy $C_i\subseteq D_i$ and $d_{\min}(D_i)\geqslant2u+1$. For every $y\in E^n$ and $\varnothing\ne P\subseteq P_{\rm dec}(y)$, at most one $c\in C$ satisfies $t_c\leqslant T$ and $|\Ic(c)|\geqslant H$ if
\begin{equation}\label{eq:intro}
                    2T-\nu_H\leqslant d-1.
\end{equation}
Under (A1)--(A3) and (D) of Section~\ref{sec:algebra} with $s\geqslant1$, at most $\binom pH$ shortening or restriction trials recover this word whenever it exists.
\end{maintheorem}
Theorem~\ref{thm:fixed-record} treats a fixed observation. For $\nu_H\geqslant a$, Theorem~\ref{thm:sharp-observed} gives conditions under which the uniform radius equals $\lfloor(d-1+a)/2\rfloor$, even for nonlinear codes.

We now turn to the number of projections. For the evaluation codes in Section~\ref{sec:algebra}, projection means applying the quotient by an $F$-subspace $B\subseteq E$ coordinatewise. The subspace polynomial $I_B$ represents this map on its image. A full-length Gabidulin decoding call covers $(y,c)$ precisely when $\rk I_B(y-c)\leqslant\lfloor(d-1-\dim B)/2\rfloor$, for $\dim B\leqslant d-1$.

In Theorem~\ref{thm:introB}, the decoder preselects kernels or single-block shortening indices using only $C,\RR,H,T$, unless otherwise stated. In the adaptive case only the first kernel is preselected. Later kernels may depend on the entire received word. Each attempted bounded-distance decoding costs one call. Only words recovered by these calls and verified against the code, rank and agreement conditions may be returned. Unique decoding stops at the first acceptance. For complete lists, $m_*(T)$ in \eqref{eq:minimax} counts the fewest kernels covering every candidate of every completion.

\begin{maintheorem}\label{thm:introB}
For every prime power $q$ and positive integer $h$, there exist a length-$66h$ code over $\mathbb F_{q^{66h}}$ with $d=28h+1$ and an observation of six blocks with $H=3$ and $\nu_3=2h$.
\begin{enumerate}
\renewcommand{\theenumi}{\roman{enumi}}\renewcommand{\labelenumi}{(\theenumi)}
\item Four projections suffice for complete lists through $\lfloor31h/2\rfloor$. For $\lfloor31h/2\rfloor<T\leqslant16h$, $m_*(T)=(3+O(q^{-1}))q^{(2T-31h)(66h-T)}$ as $q\to\infty$, uniformly in $h,T$.
\item At $T=15h$, the minimum worst-case counts are two projections and four single-block shortenings. If only the first kernel is preselected, the deterministic minimum remains two. The optimal worst-case expected count is $5/4$ for randomized projection.
\item The first rank bound allowing two candidates lies in $[15h+1,16h]$. It equals $16h$ for completions linear over $\mathbb F_{q^h}$ on each block space.
\end{enumerate}
\end{maintheorem}

The key step in Theorem~\ref{thm:minimax}(\ref{min:iv}) is the converse. A covering bound for all subspaces need not hold for errors compatible with six prescribed blocks. We construct three distributions for the same observation. For each, Lemma~\ref{lem:incidence} singles out a class of kernels. For kernels outside that class, the probability bound in \eqref{eq:joint-prob} is at most $8q^{-22h}$ times the bound within the class. The classes are disjoint. A fourth error space needs a kernel outside their union. Three quotient spaces and a $q$-Tur\'an construction~\cite[Lemma~4.8]{EV} give the matching leading constant.

We next consider the decoding time. At $15h$, randomized single-block shortening has optimal worst-case expected count $7/4$ under failure-only feedback (Theorem~\ref{thm:random}). Both orders in Table~\ref{tab:matched-projection} minimize calls on each constructed batch (31 and 46, Corollary~\ref{cor:batch}). Projection saved $32.6\%$ of calls and $12.2$--$16.6\%$ of mean online time against one of 72 minimizing four-index shortening orders. Shortening had lower medians. The constructed batches do not sample a channel distribution.

\begin{table}[!htbp]
\centering\small
\caption{Online time at rank $15h$ in milliseconds. Each row uses 30 input times, each averaged over three runs. Savings use unrounded means relative to shortening.}\label{tab:matched-projection}
\begin{tabular}{@{}rr rrr rr@{}}\toprule
 & & \multicolumn{3}{c}{Mean} & \multicolumn{2}{c}{Median}\\
\cmidrule(lr){3-5}\cmidrule(lr){6-7}
$q$ & $h$ & Projection & Shortening & Saved & Projection & Shortening\\\midrule
2 & 1 & 1.815 & 2.177 & 16.63\% & 1.769 & 1.554\\
2 & 2 & 7.726 & 9.011 & 14.27\% & 7.522 & 6.504\\
2 & 4 & 15.952 & 18.722 & 14.80\% & 15.555 & 13.288\\
2 & 5 & 58.147 & 66.198 & 12.16\% & 56.813 & 48.979\\
3 & 1 & 103.095 & 117.724 & 12.43\% & 100.485 & 87.373\\
\bottomrule\end{tabular}
\end{table}

The rank metric and maximum rank distance codes go back to Delsarte~\cite[pp.~226--241]{Delsarte} and Gabidulin~\cite[pp.~1--12]{Gabidulin}. Kadhe et al.~\cite[Thm.~1 and Construction~1]{Kadhe} studied rank locality on fixed blocks. Garnier et al.~\cite[Abstract]{GLNZ} allow basis-independent recovery. Example~\ref{subsec:accumulation} disproves the error-only condition in the preprint~\cite[Prop.~1, (19)]{KadhePreprint}.

Holzbaur, Puchinger, and Wachter-Zeh~\cite[Alg.~1 and Lemma~15]{HPW} shorten on local outputs in the Hamming metric. Chen~\cite[Thm.~2.2, Secs.~7.2--7.3]{Chen} studies rank-local shortening and Gabidulin decoding. Our comparison combines single-block shortening with decoding for known error values~\cite[Thm.~11]{Network}. We implemented both methods with the same Gabidulin decoder.

Known zero rows can reveal the error space~\cite[Sec.~VI-E]{MatrixChannels}. Subspace polynomials remove known error values~\cite[Sec.~5.3]{PWZ}. Our companion paper~\cite[Secs.~II--V]{QueryCompanion} assumes correct restrictions. Here the agreement set depends on the candidate. In Theorem~\ref{thm:introB} any two triple sums intersect in dimension at least $2h$, whereas their common intersection has dimension $h$. The pairwise bound gives uniqueness. It does not specify a kernel that covers every candidate.

Sections~\ref{sec:overlap} and~\ref{sec:sharp} establish uniqueness and its converse. Section~\ref{sec:algebra} gives the decoding algorithms. Theorems~\ref{thm:minimax} and~\ref{thm:random} determine the projection counts. The supplement gives implementation details and applications to Drinfeld module codes~\cite[Thm.~3.1]{BDM}, \cite[Def.~1.1 and Prop.~3.3]{Construction}.

\section{Uniqueness from local decoding}\label{sec:overlap}
\begin{definition}\label{def:obs}
An observation $\RR=(P,\rb,(\widehat c_i)_{i\in P})$ consists of $\varnothing\ne P\subseteq[\ell]$, $\rb\in E^{\Gamma_P}$ and $\widehat c_i=\mathcal D_i(\rb|_{\Gamma_i})\ne\bot$. Its completions form $\Comp(\RR)=\{y\in E^n:y|_{\Gamma_P}=\rb\}$. For $y\in\Comp(\RR)$ and integers $T\geqslant0$, $1\leqslant H\leqslant p$, the list is
$\llist_{T,H}(y;\RR)=\{c\in C:|\Ic_{\RR}(c)|\geqslant H,\ \rk(y-c)\leqslant T\}$.
We set $\ObsList(\RR)=\{(y,c):y\in\Comp(\RR),\,c\in\llist_{T,H}(y;\RR)\}$. Complete list decoding returns $\llist_{T,H}(y;\RR)$ for the given $y$ without repetitions. The first ambiguity occurs at $\amb(\RR,H)=\min\{T\in\mathbb Z_{\geqslant0}:\exists y\in\Comp(\RR),\ |\llist_{T,H}(y;\RR)|\geqslant2\}$, possibly $+\infty$.

For fixed $C$, local decoders and $H$, we consider any nonempty family $\mathcal O$ of observations with $|P|\geqslant H$. Its uniform decoding radius is
\[
 \Unif(\mathcal O,H)=\sup\{T\in\mathbb Z_{\geqslant0}:
 |\llist_{T,H}(y;\RR)|\leqslant1
\ \ \forall\RR\in\mathcal O,\ \forall y\in\Comp(\RR)\}.
\]
For restricted lists a fixed condition on $(\RR,y,c)$, independent of $T$, applies before counting. A finite bound is sharp if uniqueness holds through that bound and fails at the next integer for some $\RR\in\mathcal O$ and $y\in\Comp(\RR)$.
\end{definition}
Monotonicity of the lists in $T$ gives $\Unif(\mathcal O,H)=\min_{\RR\in\mathcal O}\amb(\RR,H)-1$ for the unrestricted lists, with $+\infty-1=+\infty$. In the converse, $P$ is fixed and all symbols outside $\Gamma_P$ may vary. The sufficient conditions also allow $P$ to depend on $y$. For $0\leqslant v\leqslant p$ we write
\begin{equation}\label{eq:observed-rank}
 \mu_v=\min_{J\subseteq P,\ |J|=v}a_J,\qquad
 \iota=\max\{0,2H-p\}.
\end{equation}
Here $\mu_0=0$, $\mu_p=a_P$ and $\iota$ is the least intersection size of two $H$-subsets of $P$. Table~\ref{tab:notation} summarizes the notation.

\begin{table}[!htbp]
\centering\small
\caption{Observation and list notation.}\label{tab:notation}
\begin{tabular}{@{}p{.247\linewidth}p{.704\linewidth}@{}}\toprule
Symbol & Meaning\\\midrule
$P_{\rm dec}(y),P,p$ & Indices with a local output, retained subset and its size.\\
$\Gamma_J,\rb,\widehat c_i$ & Coordinates of blocks indexed by $J$, retained symbols and output on block $i$.\\
$\RR,\Comp(\RR)$ & Observation and completions (Definition~\ref{def:obs}).\\
$\Ic(c),H,T$ & Agreement set in $P$, lower bound on its size and rank budget.\\
$\llist_{T,H},\ObsList$ & List for one completion and all completion--candidate pairs.\\
$\amb,\Unif$ & First ambiguity for one observation and uniform uniqueness radius for a family.\\
$\Err_c,t_c$ & Span of the entries of $y-c$ and its dimension.\\
$A_i,A_J,a_J$ & Residual space, sum over $J$ and dimension of this sum.\\
$\iota,\mu_v,\nu_H$ & Minimum index overlap, minimum $v$-sum dimension and minimum dimension of an intersection of two $H$-sums.\\
$\mathcal F_H,V(c),a(c)$ & Words with $H$ or more agreements, observed error span and its dimension.\\
$\pi_V,\Delta(c,c')$ & Quotient map and rank in \eqref{eq:first-ambiguity}.\\\bottomrule

\end{tabular}
\end{table}

For a subfield $F'\subseteq E$ of order $q'$, a $q'$-linearized polynomial over $E$ has the form $f(X)=\sum_{j\geqslant0}f_jX^{(q')^j}$ with finitely many nonzero coefficients. For $f\ne0$, the $q'$-degree is $\deg_{q'} f=\max\{j:f_j\ne0\}$. We set $\deg_{q'}0=-\infty$.

\begin{lemma}\label{lem:roots}
A nonzero $q'$-linearized polynomial $f$ defines an $F'$-linear map on $E$ with $\dim_{F'}\ker f\leqslant\deg_{q'}f$. For an $F'$-subspace $U\subseteq E$, the subspace polynomial $I_U(X)=\prod_{\alpha\in U}(X-\alpha)$ is the unique monic $q'$-linearized polynomial of $q'$-degree $\dim_{F'}U$ with kernel $U$.
\end{lemma}
\begin{IEEEproof}
The Frobenius powers $X^{(q')^j}$ are $F'$-linear. If $\deg_{q'}f=a$, the ordinary degree $(q')^a$ bounds the number of distinct roots. The kernel is an $F'$-space, so its dimension is at most $a$.

The product starts with $I_{\{0\}}=X$. When $I_U$ is $F'$-linear and $\alpha\notin U$, the cosets of $U$ give $I_{U+F'\alpha}=\prod_{\lambda\in F'}(I_U-\lambda I_U(\alpha)) =(X^{q'}-I_U(\alpha)^{q'-1}X)\circ I_U.$ Induction proves linearity and the degree assertion. Subtracting two such monic polynomials gives a polynomial of smaller degree vanishing on $U$. The dimension bound forces their difference to be zero.
\end{IEEEproof}

The monic annihilator of $U$ is $I_U$. Its product formula is independent of the choice of subfield over which $U$ is linear.

\begin{example}\label{subsec:accumulation}
For zero erasures, the proposed sufficient condition in~\cite[Proposition~1, (17)--(19)]{KadhePreprint} subtracts twice the sum of the locally correctable ranks from twice the global error rank. The condition fails even for independent local residual spaces.

In~\cite[Construction~1]{KadhePreprint}, $G_4=\mathbb F_{q^4}$ is a subfield of $E=\mathbb F_{q^{16}}$. A $G_4$-basis $\omega_1,\ldots,\omega_4$ of $E$ gives the four blocks $\omega_iG_4$. Evaluation of the $E$-span of $X,X^{q^4},X^{q^8}$ on $F$-bases of the blocks gives a code with $R=4$. The local maps are all scalar multiplications. Thus $r=\dim_E C_i=1$ and $d_{\min}(C_i)=4$. We take $u=\lfloor(R-r)/2\rfloor=1$. Lemma~\ref{lem:roots} over $G_4$ bounds the kernel dimension by two over $G_4$, hence by eight over $F$. The global distance is at least eight. The monic annihilator $I_{\omega_1G_4\oplus\omega_2G_4}$ attains eight. Its evaluation $\delta$ has eight independent entries in the last two blocks.

On blocks 3 and 4, $e$ retains only the first two entries of $\delta$ per block. On blocks 1 and 2 it has one nonzero entry each, the first entry of block 3 and the third of block 4 of $\delta$, respectively.

The second error $e'=e-\delta$ retains the negatives of the last two entries on each of blocks 3 and 4. Each error has rank five and block ranks $(1,1,2,2)$. For $P=\{1,2\}$ and $H=2$ we have $\widehat c_1=\widehat c_2=0$. Thus $\Ic(0)=\Ic(\delta)=P$. The two transmissions satisfy $2\cdot5-2\cdot1-2\cdot1=6\leqslant7$ and give the same received word. The two retained residuals span a space of dimension two. The uniform bound in Theorem~\ref{thm:trusted-radius} would require $2\cdot5-2\leqslant7$, which fails. Setting the common nonzero entries in blocks 1 and 2 to one value outside $\langle\delta\rangle$ preserves both ranks and all block ranks. The residual space then has dimension one.
\end{example}

\subsection{Two codewords for the same completion}
The unobserved coordinates are $\overline{\Gamma}_P=[n]\setminus\Gamma_P$. The local agreement condition gives $\mathcal F_H=\{c'\in C:|\Ic(c')|\geqslant H\}$. For $c\in\mathcal F_H$, the space $V(c)=\langle\rb-c|_{\Gamma_P}\rangle$ uses all retained blocks. Its dimension is $a(c)=\dim V(c)$. For an $F$-subspace $V\subseteq E$, the quotient map $\pi_V:E\to E/V$ acts coordinatewise. We denote the rank of $\pi_{V(c)+V(c')}((c-c')|_{\overline{\Gamma}_P})$ by $\Delta(c,c')$.

\begin{theorem}\label{thm:fixed-record}
For fixed $\RR$ and $H$, the first rank bound admitting two candidates is
\begin{equation}\label{eq:first-ambiguity}
 \amb(\RR,H)=\min_{\substack{c,c'\in\mathcal F_H\\c\ne c'}}
   \max\left\{a(c),\ a(c'),\
       \left\lceil\frac{a(c)+a(c')+\Delta(c,c')}{2}\right\rceil\right\}.
\end{equation}
\end{theorem}
\begin{IEEEproof}
For a pair $c,c'$ of candidates we have $a(c),a(c')\leqslant T$. In the quotient by $V=V(c)+V(c')$, the two errors have ranks at most $T-a(c)$ and $T-a(c')$. Their difference has rank $\Delta(c,c')$. The triangle inequality gives $2T\geqslant a(c)+a(c')+\Delta(c,c')$.

Conversely, the three inequalities permit a partition of a basis of the projected difference space. The two parts have sizes at most $T-a(c)$ and $T-a(c')$. We lift their elements to $E$ and expand each projected difference in this basis. The resulting tuples $\mathbf z,\mathbf z'$ have ranks at most the respective part sizes. With the second component negated, $(c'-c)|_{\overline{\Gamma}_P}-\mathbf z+\mathbf z'$ has entries in $V$. Each such entry is a difference of elements of $V(c)$ and $V(c')$. Thus $(c'-c)|_{\overline{\Gamma}_P}=\mathbf z-\mathbf z'+\mathbf v-\mathbf v'$ for tuples $\mathbf v,\mathbf v'$ over these two spaces. The choice $y|_{\overline{\Gamma}_P}=c|_{\overline{\Gamma}_P}+\mathbf z+\mathbf v=c'|_{\overline{\Gamma}_P}+\mathbf z'+\mathbf v'$ gives both required ranks. The argument includes $\overline{\Gamma}_P=\varnothing$.
\end{IEEEproof}

\subsection{Intersection of residual spaces}
The test in Theorem~\ref{thm:observed} avoids the search over global pairs in \eqref{eq:first-ambiguity}.
\begin{theorem}\label{thm:observed}
For $1\leqslant H\leqslant p$ we have $0\leqslant\iota\leqslant H$. The quantities in \eqref{eq:nu} and \eqref{eq:observed-rank} satisfy
\begin{equation}\label{eq:nu-bounds}
 \max\{\mu_\iota,\,2\mu_H-a_P\}\leqslant\nu_H\leqslant\mu_H.
\end{equation}
Condition~\eqref{eq:intro} implies $|\llist_{T,H}(y;\RR)|\leqslant1$. A candidate $c$ of error rank $t_c=\rk(y-c)$ is unique if
\begin{equation}\label{eq:candidate-test}
 t_c+T-\min_{\substack{J\subseteq P,\ |J|=H\\ a_J\leqslant T}}
        \dim(\Err_c\cap A_J)<d.
\end{equation}
\end{theorem}
\begin{IEEEproof}
For two $H$-subsets $J,J'$ of $P$, the intersection contains $A_{J\cap J'}$ and $|J\cap J'|\geqslant \iota$. The identity $\dim(A_J\cap A_{J'})=a_J+a_{J'}-a_{J\cup J'}$ gives the second lower bound. The choice $J'=J$ gives the upper bound.

For candidates $c,c'$, there exist $H$-subsets $J\subseteq\Ic(c)$ and $J'\subseteq\Ic(c')$. We have $A_J\subseteq\Err_c$ and $A_{J'}\subseteq\Err_{c'}$. Hence
\begin{equation}\label{eq:overlap-bound}
 \rk(c-c')\leqslant\dim(\Err_c+\Err_{c'})
 \leqslant t_c+t_{c'}-\dim(A_J\cap A_{J'}).
\end{equation}
Under \eqref{eq:intro} the right side is less than $d$. The same argument with $\Err_c$ in place of $A_J$ gives \eqref{eq:candidate-test}, since $a_{J'}\leqslant T$.
\end{IEEEproof}

Every competing $J'$ contains at least $\iota_c=\max\{0,|\Ic(c)|+H-p\}$ indices of $\Ic(c)$. Therefore $\min_{J\subseteq\Ic(c),\,|J|=\iota_c}a_J$ is a lower bound for the minimum in \eqref{eq:candidate-test}.

If the $A_i$ form a direct sum, then $\nu_H=\mu_\iota$ is the sum of the $\iota$ smallest dimensions. Two $H$-sets can intersect exactly on the minimizing indices since $2H-\iota\leqslant p$. Given all $H$-sum dimensions, at most $\binom pH(\binom pH+1)/2$ union ranks suffice in general. The bounds in \eqref{eq:nu-bounds} include uniqueness by distance, common indices and (for evaluation codes) projection on $A_P$ when its dimension is at most $d-1$.

\section{Optimal uniform decoding radii}\label{sec:sharp}
In this section, $s,r,b$ are integers with $1\leqslant s<\ell$ and $1\leqslant b\leqslant r<R$.
\subsection{A converse for prescribed intersection dimension}
The code satisfies
\begin{equation}\label{eq:optimal}
 \begin{split}
 n=\ell R,\qquad & |C|=|E|^{sr+b},\qquad |C_i|\leqslant |E|^r,\\
 &d=(\ell-s)R-b+1,\qquad u=\lfloor(R-r)/2\rfloor.
 \end{split}
\end{equation}
Each local code $D_i$ has distance at least $R-r+1$. Equality in the locality bound~\cite[Thm.~1]{Kadhe} is assumed in \eqref{eq:optimal}. Linearity is unnecessary.

\begin{lemma}\label{lem:zero}
For any $s$ blocks and any $b-1$ additional coordinates, two distinct codewords agree on all the specified positions. The remaining $d$ entries of their difference are $F$-independent. Restriction to any $s+1$ blocks is injective.
\end{lemma}
\begin{IEEEproof}
There are at most $|E|^{sr+b-1}$ restrictions to the specified coordinates. This number is smaller than $|C|$. Any two words with the same restriction differ in rank at least $d$ on at most $d$ coordinates. Agreement on $s+1$ blocks would leave at most $n-(s+1)R<d$ coordinates.
\end{IEEEproof}

If $2H>p+s$, any two candidates agree on at least $s+1$ blocks. Lemma~\ref{lem:zero} gives uniqueness at every rank. For $0\leqslant a\leqslant d-1$ we write $T_a=\lfloor(d-1+a)/2\rfloor$. For fixed $p,H$, the observation family of interest is $\mathcal O_{p,H}(a)=\{\RR:|P|=p,\ \nu_H(\RR)\geqslant a\}$.

\begin{theorem}\label{thm:sharp-observed}
The code satisfies \eqref{eq:optimal}. The integer parameters satisfy $2H\leqslant p+s$ and $0\leqslant a\leqslant\min(Hu,d-1)$. We also assume
\begin{enumerate}
\renewcommand{\theenumi}{\roman{enumi}}\renewcommand{\labelenumi}{(\theenumi)}
\item\label{sharp:span} There is an indexed family of $p$ subspaces of an $a$-dimensional $F$-space, each of dimension at most $u$, such that any $H$ span the space.
\item\label{sharp:parity} At least one of $p<\ell$, $\ell-s$ even, and $a\geqslant R-b$ holds.
\end{enumerate}
The uniform radius is $\Unif(\mathcal O_{p,H}(a),H)=T_a$. For $a=0$, the zero subspaces satisfy (\ref{sharp:span}) and $T_0=\tau$. Condition (\ref{sharp:parity}) still applies.
For every $P\subseteq[\ell]$ of size $p$ there are observations with $\nu_H=\mu_H=a_P=a$ and two candidates at $T_a+1$. Their error ranks are $\lfloor(d+a)/2\rfloor$ and $\lceil(d+a)/2\rceil$.
\end{theorem}
\begin{IEEEproof}
Theorem~\ref{thm:observed} proves uniqueness through $T_a$. For the converse, a set $S$ of $s$ indices can contain $p_S=\min(p,s)$ indices of $P$. We partition $P\setminus S$ into $P_0,P_1$ with sizes differing by at most one. For $g=0,1$ we have $p_S+|P_g|\geqslant\min(p,\lfloor(p+s)/2\rfloor)\geqslant H$.

We partition the coordinates outside $\Gamma_S$ into two sets $\Omega_0,\Omega_1$, initially assigning $\Gamma_{P_g}$ to $\Omega_{1-g}$ for $g=0,1$. The sizes differ by zero or $R$. The remaining coordinates outside $\Gamma_S$ are assigned successively to a smaller set, with ties broken arbitrarily. One free block suffices to reduce the difference to at most one. Without a free block, a difference of $R$ occurs only for $p=\ell$ and $\ell-s$ odd. We remove $b-1$ coordinates, each time from a larger set, and denote their set by $\Omega_{\rm del}$. The final difference is then $R-b+1$ in the exceptional case and at most one otherwise.

Lemma~\ref{lem:zero} gives $c_0,c_1$ agreeing on $\Gamma_S$ and on the removed positions. For $\delta=c_1-c_0$ the spaces $Z_g=\langle\delta|_{\Omega_g}\rangle$ form a direct sum of dimension $d$. There are subspaces $Z_g'\subseteq Z_g$ of total dimension $a$ for which $\dim(Z_0/Z_0')$ and $\dim(Z_1/Z_1')$ differ by at most one. Indeed, each increment of $\dim Z_g'$ can reduce the larger quotient dimension by one. In the exceptional case condition (\ref{sharp:parity}) supplies the required $R-b$ increments.

We identify the space in (\ref{sharp:span}) with $A=Z_0'\oplus Z_1'$. Each assigned $A_i$ is spanned by a tuple $\mathbf a_i\in E^R$ since $\dim A_i\leqslant u<R$. On $P\cap S$ the received block is $c_0|_{\Gamma_i}+\mathbf a_i$, and on $P_g$ it is $c_g|_{\Gamma_i}+\mathbf a_i$. Thus each specified restriction is returned. Outside $\Gamma_P$, the received symbols equal the common symbols on $\Gamma_S\cup \Omega_{\rm del}$ and those of $c_{1-g}$ on $\Omega_g$.

Each error space contains $A$ by (\ref{sharp:span}). Modulo $A$ the error for $c_g$ has exactly the span of $\delta|_{\Omega_g}$, up to sign. Thus its rank is $a+\dim(Z_g/Z_g')$. The ranks sum to $d+a$ and differ by at most one. Condition (\ref{sharp:span}) gives $\nu_H=\mu_H=a_P=a$. Adding the same residuals to one word with zero errors elsewhere also realizes rank $a\leqslant T_a$.
\end{IEEEproof}

For $a\leqslant u$ all subspaces may equal $A$. For $u>0$ and $p\leqslant q^u+1$, the vectors $(1,\alpha,\ldots,\alpha^{H-1})$ for $\alpha\in\mathbb F_{q^u}$ and the last unit vector give $q^u+1$ choices. We use the $\mathbb F_{q^u}$-lines they generate. Any $H$ of these lines span $\mathbb F_{q^u}^{\,H}$ by the Vandermonde determinant. For $H=1$ the single line can be repeated. An $F$-linear surjection onto $A$ preserves spanning and needs no embedding of the extension in $E$.

Alternatively, we may sample $pu$ vectors independently and uniformly from $A$ and take the spans of $p$ disjoint groups of $u$ draws. For each hyperplane and each $H$-subset the probability of containment is $q^{-uH}$. A union bound proves existence if $\binom pH(q^a-1)q^{-uH}/(q-1)<1$. If $\iota>0$ and any $\iota$ subspaces span $A$, the same converse and \eqref{eq:nu-bounds} give the exact radius under $\mu_\iota\geqslant a$.

\subsection{Independent residual spaces and bounds on block ranks}

\begin{lemma}\label{lem:match-observed}
Under \eqref{eq:optimal}, we write $\ell-s=2\ell_0+\chi$, where $\ell_0$ is a nonnegative integer and $\chi\in\{0,1\}$. Suppose $\lambda,a$ are integers with $0\leqslant\lambda\leqslant u$ and $0\leqslant a\leqslant\min(su,d-2\ell_0\lambda)$. For any $s$ designated blocks there are words $c_0\ne c_1$ agreeing there and a vector $y$ with the following properties.
\begin{enumerate}
\renewcommand{\theenumi}{\roman{enumi}}\renewcommand{\labelenumi}{(\theenumi)}
\item The ranks of $e^{(g)}=y-c_g$, $g=0,1$, are $\lfloor(d+a)/2\rfloor$ and $\lceil(d+a)/2\rceil$ in some order.
\item The errors on the designated blocks coincide and span an $a$-space $A$. Up to an $F$-linear isomorphism, any $s$ subspaces of dimension at most $u$ spanning $A$ can be the block spans.
\item For each $g$ there are $\ell_0$ other blocks where $e^{(g)}$ has rank $\lambda$ and $e^{(1-g)}$ has rank greater than $u$. The $2\ell_0$ spaces of dimension $\lambda$ and $A$ form a direct sum.
\end{enumerate}
\end{lemma}
\begin{IEEEproof}
The designated blocks have index set $S$. The remaining indices form two sets $P_0,P_1$ of size $\ell_0$ and an additional singleton if $\chi=1$. In Lemma~\ref{lem:zero}, we distribute the $b-1$ extra zeros as evenly as possible between one block of each $P_g$. For $\ell_0=0$ all extra zeros lie on the singleton. The block spans of $\delta=c_1-c_0$ outside $S$ form a direct sum.

On $i\in P_g$ a $\lambda$-space is assigned to $g$ and a complement to $1-g$. The complement has dimension at least $R-b+1-\lambda\geqslant u+1$ since $2u\leqslant R-r$. The two totals of the complement dimensions differ by at most one. The singleton span, if present, splits evenly up to one dimension, with the larger part assigned to the smaller total. The complements and singleton parts give spaces $Z_g$. Thus $|\dim Z_0-\dim Z_1|\leqslant1$ and $\dim Z_0+\dim Z_1=d-2\ell_0\lambda\geqslant a$. The balancing argument of Theorem~\ref{thm:sharp-observed} gives $Z_g'\subseteq Z_g$ of total dimension $a$ with quotient dimensions differing by at most one.

Outside $\Gamma_S$, $e^{(0)}$ is the component of $\delta$ in the summands assigned to zero, and $e^{(1)}=e^{(0)}-\delta$. On $\Gamma_S$ the two errors coincide with tuples spanning the prescribed subspaces of $A=Z_0'\oplus Z_1'$. Hence $c_0+e^{(0)}=c_1+e^{(1)}$. The direct sums give $\rk e^{(g)}=\ell_0\lambda+a+\dim Z_g-\dim Z_g'$. These ranks sum to $d+a$ and differ by at most one.
\end{IEEEproof}

\begin{corollary}\label{cor:independent}
For the code in~\eqref{eq:optimal}, the integers $\ell_0,\lambda,p,H$ satisfy $p=\ell=s+2\ell_0$, $\ell_0\geqslant1$, $H=s+\ell_0$, $1\leqslant\lambda\leqslant u$ and $d\geqslant\ell\lambda$. Then $\Unif(\mathcal O_{\ell,H}(s\lambda),H)=T_{s\lambda}$. The first ambiguity can have all $\ell$ residual spaces of dimension $\lambda$ in direct sum.
\end{corollary}
\begin{IEEEproof}
The claim follows from Theorem~\ref{thm:observed} and Lemma~\ref{lem:match-observed} with $a=s\lambda$. We decompose the common space into $s$ summands of dimension $\lambda$, one per common block. On each of the other $2\ell_0$ blocks, exactly one of the two errors has rank at most $u$. Both words satisfy $|\Ic(c)|=H$. All residual spaces are independent, so $\nu_H=\mu_s=s\lambda$. The larger rank is $T_{s\lambda}+1$.
\end{IEEEproof}

Corollary~\ref{cor:independent} requires only $\nu_H\geqslant s\lambda$ when all blocks are retained. Its construction also gives independent residual spaces. Imposing independence and dimension $\lambda$ on every $A_i$ also forces $t_c\geqslant H\lambda$. At $d=\ell\lambda$, for example, $T_{s\lambda}=H\lambda-1$, so no candidate in the restricted list has rank at most $T_{s\lambda}$.

\begin{corollary}\label{cor:individual}
The code satisfies~\eqref{eq:optimal}. The parameter $\lambda$ is an integer in $[0,u]$. The candidate condition on blocks is $|\{i\in[\ell]:\lambda\leqslant\rk((y-c)|_{\Gamma_i})\leqslant u\}|\geqslant H$. For $2H>\ell+s$ the word is determined at every rank. For $\ell<2H\leqslant\ell+s$ the exact uniform radius is $T_\lambda$. For $\lambda=0$ this radius remains exact when $2H\leqslant\ell$.
\end{corollary}
\begin{IEEEproof}
The receiver retains all indices in $P_{\rm dec}(y)$ with residual rank at least $\lambda$. By \eqref{eq:agreements}, $\Ic(c)$ is precisely the set of blocks in the candidate condition. If fewer than $H$ indices remain, there is no candidate. For $2H>\ell+s$, Lemma~\ref{lem:zero} applies to the common indices. For $\ell<2H\leqslant\ell+s$, we have $\iota\geqslant1$ and $\nu_H\geqslant\mu_1\geqslant\lambda$. For $\lambda=0$ ordinary distance suffices through $T_0$.

With $\ell_0=\lfloor(\ell-s)/2\rfloor$, Lemma~\ref{lem:match-observed} applies with $a=\lambda$ and the same $\lambda$-space on all common blocks. Its condition is $(2\ell_0+1)\lambda\leqslant d$. For $\ell_0=0$ it follows from $2\lambda\leqslant R-r$ and $d=R-b+1$. For $\ell_0\geqslant1$, $(2\ell_0+1)\lambda\leqslant(2\ell_0-1)R+(R-b)$ since $2\lambda\leqslant R-b$ and $(2\ell_0-1)\lambda\leqslant(2\ell_0-1)R$. Each candidate has at least $s+\ell_0=\lfloor(\ell+s)/2\rfloor$ qualifying blocks.
\end{IEEEproof}

\section{List decoding by shortening}\label{sec:algebra}
We use the $q$-linearized polynomials of Lemma~\ref{lem:roots} with $F'=F$. For $k'\geqslant1$, $\mathcal P_{<k'}$ is the $E$-space of such polynomials $f$ with $\deg_q f<k'$. Composition has identity $X$.

The evaluation points form an $F$-independent tuple $\theta=(\theta_j)_{j=1}^{n'}\in E^{n'}$. Then $\ev_\theta(f)=(f(\theta_j))_{j=1}^{n'}$ and $\Gab_{k'}(\theta)=\ev_\theta(\mathcal P_{<k'})$ for $1\leqslant k'\leqslant n'$. Table~\ref{tab:eval} supplements Table~\ref{tab:notation}.

Section~\ref{sec:sharp} requires $s\geqslant1$ for the constructions on designated blocks. The evaluation model also includes $s=0$. In that case shortening on $s$ blocks leaves the original code. In this section, dimensions of codes and polynomial spaces are over $E$. We take spans of evaluation points and error spaces over $F$.
\begin{enumerate}
\renewcommand{\theenumi}{\roman{enumi}}\renewcommand{\labelenumi}{(\theenumi)}
\item[(A1)] $\beta$ lists bases of $\ell$ spaces $W_i\subset E$ of dimension $R$ over $F$ in direct sum, so $n=\ell R\leqslant M$.
\item[(A2)] $C=\ev_\beta(\mathcal M)$ for an $E$-linear $\mathcal M\subseteq\mathcal P_{<K}$ of dimension $k=sr+b$, with $K=sR+b$, $1\leqslant b\leqslant r<R$, $0\leqslant s<\ell$. Thus $s=\lfloor(k-1)/r\rfloor$.
\item[(A3)] $\dim_E C_i\leqslant r$ for each local restriction.
\end{enumerate}
For decoding we also assume\phantomsection\label{hyp:local-decoding}
\begin{enumerate}
\renewcommand{\theenumi}{\roman{enumi}}\renewcommand{\labelenumi}{(\theenumi)}
\item[(D)] Each $C_i$ lies in an $E$-linear $D_i$ of distance at least $R-r+1$, decoded as in Section~\ref{sec:intro} with $u=\lfloor(R-r)/2\rfloor$.
\end{enumerate}
Puncturing any $R-r$ positions is injective on $D_i$, so (D) implies (A3). We implement $D_i=\Gab_r(\gamma_i)$ with independent $\gamma_i$ possibly different from $\beta|_{\Gamma_i}$ (Sections~\ref{sec:instances} and~\ref{Full-sec:arith}).
\begin{table}[!htbp]
\centering\small
\caption{Evaluation and shortening.}\label{tab:eval}
\begin{tabular}{@{}p{.246\linewidth}p{.706\linewidth}@{}}\toprule
Symbol & Meaning\\\midrule
$k,r,s,b,K$ & Message dimension and local bound, quotient $\lfloor(k-1)/r\rfloor$, remainder $k-sr$ and ambient dimension $sR+b$.\\
$\beta,W_i,\gamma_i$ & Global points, span on block $i$ and local points.\\
$I_U,W_J$ & Monic subspace polynomial and $\bigoplus_{i\in J}W_i$.\\
$C^{(J)},\mathcal M^{(J)}$ & Shortened code and corresponding quotient polynomials.\\
$L_J,K_J,\beta^{(J)}$ & $n-vR$, $K-vR$ and remaining points mapped by $I_{W_J}$.\\
$A,a,d_J(A)$ & Known error space, its dimension and minimum quotient rank.\\
$\tau,\tau_{\rm Gab}(n',k')$ & Radius from $d$ alone and radius $\lfloor(n'-k')/2\rfloor$ of a Gabidulin code.\\
$\rho,\rho'$ & Total and remaining rank budgets, $\rho'=\rho-a$.\\\bottomrule

\end{tabular}
\end{table}

\subsection{Shortening on complete blocks}
For an $F$-subspace $U\subseteq E$, Lemma~\ref{lem:roots} gives $\ker I_U=U$ and $\deg_q I_U=\dim U$. The $q$-degrees of nonzero polynomials add under composition. Right division gives $f=g\circ I_U+R_f$ with $\deg_q R_f<\dim U$. If $f$ vanishes on $U$, then $R_f$ vanishes on $U$, so Lemma~\ref{lem:roots} gives $R_f=0$.

As in~\cite[Sec.~7.3]{Chen}, exact left division by a nonzero linearized polynomial $f_1$ asks for a linearized polynomial $g$ satisfying $f=f_1\circ g$ in $E[X]$. For leading terms $\lambda X^{q^j}$ of $f_1$ and $\mu X^{q^{j+i}}$ of $f$ with $i\geqslant0$, subtraction of $f_1\circ(\alpha X^{q^i})$ lowers the degree when $\lambda\alpha^{q^j}=\mu$. Frobenius is bijective on $E$, so $\alpha$ is unique. A nonzero remainder of $q$-degree below $j$ causes rejection.

By Lemma~\ref{lem:roots}, $\Gab_{k'}(\theta)$ has distance $n'-k'+1$, attained by annihilating a $(k'-1)$-space in $\langle\theta\rangle$. Evaluation is injective for $k'\leqslant n'$ and bijective at equality. Chen~\cite[Secs.~3.1 and 7.2]{Chen} studies related shortened codes.

At each global decoding step, the ambient code is the specified Gabidulin code $\Gab_{k'}(\theta)$ containing the relevant evaluation code. Its bounded-distance decoding radius is $\tau_{\rm Gab}(n',k')=\lfloor(n'-k')/2\rfloor$. At any requested radius up to this bound, the decoder returns the unique word within that radius, or $\bot$ if none exists. Before shortening or projection the ambient code is $\Gab_K(\beta)$. The local decoders $\mathcal D_i$ act on $D_i$ and use radius $u$.

\begin{theorem}\label{thm:shorten}
Under (A1)--(A3), $S\subseteq[\ell]$ has size $s$, $W_S=\bigoplus_{i\in S}W_i$ and $L=(\ell-s)R$. The remaining evaluation points are $\beta^{(S)}=(I_{W_S}(\beta_j):j\notin\Gamma_S)$ in coordinate order.
\begin{enumerate}
\renewcommand{\theenumi}{\roman{enumi}}\renewcommand{\labelenumi}{(\theenumi)}
\item\label{short:i} Restriction from $C$ onto $\prod_{i\in S} C_i$ is surjective, and $\beta^{(S)}$ is $F$-independent. For any tuple of local words in this product, the words of $C$ with these restrictions project onto a translate of $\Gab_b(\beta^{(S)})$ on the remaining coordinates.
\item\label{short:ii} The minimum rank distance of $C$ is
\begin{equation}\label{eq:core-distance}
 d=L-b+1=n-K+1.
\end{equation}
\item\label{short:iii} For every subset $J$ of blocks, with $\Gamma_J=\bigcup_{i\in J}\Gamma_i$, one has $\dim_E C|_{\Gamma_J}=\min(|J|r,k)$.
\end{enumerate}
\end{theorem}
\begin{IEEEproof}
The kernel of restriction to $S$ has dimension at least $k-sr=b$. Its polynomials vanish on $W_S$, hence factor on the right by $I_{W_S}$ of $q$-degree $sR$. The quotient has $q$-degree below $b$. Composition on the right is injective and $E$-linear, so dimensions force
\begin{equation}\label{eq:core-kernel}
 \ker(\mathcal M\longrightarrow C|_{\Gamma_S})
   =\{g\circ I_{W_S}:g\in\mathcal P_{<b}\}.
\end{equation}
The image has dimension $sr$. It lies in $\prod_{i\in S} C_i$, whose dimension is at most $sr$ by (A3). Thus the image is the product. On the complementary span $I_{W_S}$ is injective by (A1), so $\beta^{(S)}$ is independent. Evaluating~\eqref{eq:core-kernel} there and translating by any lift proves (\ref{short:i}). Extending a minimum word of $\Gab_b(\beta^{(S)})$ by zeros gives $d\leqslant L-b+1$. Inclusion in $\Gab_K(\beta)$ gives the reverse inequality.

For $|J|\leqslant s$, we extend $J$ to $s$ blocks and project the product onto $J$. Each factor has dimension $r$ when $s>0$, and the empty restriction has rank zero. For $|J|>s$, vanishing on $|J|R\geqslant K$ independent points forces the message to vanish, proving (\ref{short:iii}).
\end{IEEEproof}

For $s>0$ under (D), $C_i=D_i$ by dimension and $d_{\min}(C_i)=R-r+1$ by Singleton. Thus~\eqref{eq:core-distance} attains the locality bound~\cite[Thm.~1]{Kadhe}. For $s=0$, $C=\Gab_b(\beta)$.

\begin{example}\label{ex:localcond}
Conversely (A1)--(A3) need not imply (D). For example, $F=\mathbb F_2$, $E=\mathbb F_{2^8}$, $W_1=\mathbb F_{16}$, $W_2=\alpha W_1$ with $\alpha\notin W_1$, and $R=4$, $r=2$, $s=b=1$. In $\mathcal M=\langle X,X^{16},I_V\rangle_E$ for a three-space $V\subset W_1$, the $q$-degrees are distinct below $K=5$. The first two evaluations are proportional on each block, yet $I_V$ has rank one on $W_1$, precluding distance three.
\end{example}
For $v=|J|\leqslant s$, we use $W_J=\bigoplus_{i\in J} W_i$ and $\beta^{(J)}=(I_{W_J}(\beta_j):j\notin\Gamma_J)$ in coordinate order. The shortened code is $C^{(J)}=\{c|_{[n]\setminus\Gamma_J}:c\in C,\ c|_{\Gamma_J}=0\}$. Its length is $L_J=n-vR$. Its message space is $\mathcal M^{(J)}=\{g:g\circ I_{W_J}\in\mathcal M\}\subseteq\mathcal P_{<K_J}, \  K_J=K-vR.$ Right division and Theorem~\ref{thm:shorten}(\ref{short:iii}) give dimension $k-vr$. The remaining $I_{W_J}(W_i)$ are in direct sum with dimensions $R$ and the puncturings remain in $C_i$. Hence (A1)--(A3) persist with $\ell-v,s-v$, as does (D) when assumed. The distance stays $d=n-K+1$ by~\eqref{eq:core-distance}. At $v=s$ the messages fill $\mathcal P_{<b}$, and at $v>s$ shortening gives zero.

In the decoding arguments, $y=c+e$ with $c=\ev_\beta(f)$. As in Table~\ref{tab:notation}, $\Err=\Err_c=\langle e\rangle$ and $t=t_c=\dim\Err$ for this pair.
\subsection{Decoding with known restrictions}\label{subsec:trusted}
For $v=|J|\leqslant s$, a lift of $c|_{\Gamma_J}$ is any $c_{\rm ext}\in C$ with $c_{\rm ext}|_{\Gamma_J}=c|_{\Gamma_J}$. The space $A=\langle(y-c_{\rm ext})|_{\Gamma_J}\rangle$ has dimension $a$. As in~\cite[Secs.~II--III]{QueryCompanion}, the minimum quotient rank is
\begin{equation}\label{eq:trusted-dist}
 d_J(A)=\min_{0\ne x\in C^{(J)}}\rk\bigl(\pi_A(x)\bigr).
\end{equation}
Since $\ker I_A=A$, the induced injection $E/A\to E$ preserves rank. In particular $d_J(A)=0$ exactly when distinct lifts agree modulo $A$.

\begin{theorem}\label{thm:trusted-radius}
Under (A1)--(A3), the total rank bound is an integer $\rho\geqslant a$.
\begin{enumerate}
\renewcommand{\theenumi}{\roman{enumi}}\renewcommand{\labelenumi}{(\theenumi)}
\item\label{trust:fixed} For fixed $y|_{\Gamma_J}$ and known $c|_{\Gamma_J}$, every completion of the received symbols lies within distance $\rho$ of at most one codeword extending $c|_{\Gamma_J}$ if and only if
\begin{equation}\label{eq:trusted-fixed}
 2(\rho-a)<d_J(A).
\end{equation}
\item\label{trust:all} For $0\leqslant a\leqslant vR$, uniqueness holds uniformly over all known restrictions and all selected errors spanning an $a$-space exactly when
\begin{equation}\label{eq:trusted-threshold}
 2\rho-a\leqslant d-1.
\end{equation}
In this range there is a decoder using polynomially many field operations. If $a\leqslant vu$ and (D) holds, the converse can have every selected block within its guaranteed local radius in both competing transmissions.
\end{enumerate}
\end{theorem}
\begin{IEEEproof}
The lifts form an affine translate of the restriction kernel. Their nonzero differences on the remaining coordinates run through $C^{(J)}\setminus\{0\}$. In the quotient argument of Theorem~\ref{thm:fixed-record}, the observed coordinates are now exactly $\Gamma_J$. Both observed error spaces equal $A$. The argument uses no local decoder and includes $v=0$ and $a>vu$. The first ambiguity occurs at $a+\lceil d_J(A)/2\rceil$, even for $d_J(A)=0$. This proves (\ref{trust:fixed}).
Projection loses at most $a$ dimensions, so $d_J(A)\geqslant\max(0,d-a)$. Equality holds if $A$ lies in the span of a minimum word or contains it, according as $a\leqslant d$ or $a>d$. We realize $A$ by placing a basis in the $vR$ selected positions and zeros elsewhere. If $a\leqslant vu$, we place at most $u$ per block, ensuring correct local decisions under (D) for both lifts. Substitution in (\ref{trust:fixed}) yields~\eqref{eq:trusted-threshold}.

Outside $\Gamma_J$, applying $I_A$ to $y-c_{\rm ext}$ gives evaluations of $I_A\circ g$ with $g\in\mathcal M^{(J)}$, plus projected errors. Their rank is at most $\rho'=\rho-a$ because the full error span contains $A$. Under~\eqref{eq:trusted-threshold}, $K_J+a+2\rho'=K_J+2\rho-a\leqslant L_J$. The containing code is $\Gab_{K_J+a}(\beta^{(J)})$. Its radius is $\tau_{\rm Gab}(L_J,K_J+a)=\lfloor(d-1-a)/2\rfloor\geqslant\rho'$. Decoding at radius $\rho'$ returns $I_A\circ g$. Exact left division by $I_A$ recovers $g$. The decoder checks membership and rank after adding $c_{\rm ext}$. The lift and the decoding step use linear systems.
\end{IEEEproof}

Thus the known-value bound~\cite[Thm.~11]{Network} is sharp, giving radius $\lfloor(d-1+a)/2\rfloor$ for $a<d$ and no uniform guarantee even at $\rho=a$ otherwise.

We recall the interpolation decoder~\cite[Sec.~7.3, (81)--(82)]{Chen}. For $n'$ independent points $\theta_j$ and $k'+2\rho\leqslant n'$, it seeks a nonzero pair $(\Omega,\sigma)$ with $\Omega(\theta_j)=\sigma(y_j)$, $\deg_q\Omega<k'+\rho$ and $\deg_q\sigma\leqslant\rho$. For $y_j=f(\theta_j)+e_j$, $\deg_q f<k'$ and $t=\rk e\leqslant\rho$, one solution is $(I_{\langle e\rangle}\circ f,I_{\langle e\rangle})$.

By Lemma~\ref{lem:roots}, $\sigma=0$ forces $\Omega=0$. On the $(n'-t)$-dimensional kernel of the $F$-linear map $\theta_j\mapsto e_j$, $\Omega-\sigma\circ f$ vanishes. Its $q$-degree is below $k'+\rho\leqslant n'-t$, so it is identically zero. The decoder returns the exact left quotient only if $\deg_q f<k'$ and $\rk(y-\ev_\theta(f))\leqslant\rho$. A missing solution, failed division or failed check gives $\bot$.

\subsection{Unknown indices of correct local decodings}
A trial tests one $v$-subset $J\subseteq P$. A call is one invocation of a Gabidulin bounded-distance decoder, including an invocation that fails. A trial rejected before decoding makes no call. Restriction inversion means solving $c|_{\Gamma_i}=\widehat c_i$ for $i\in J$ with $c\in C$. If $v>s$, Theorem~\ref{thm:shorten}(\ref{short:iii}) gives at most one solution.
\begin{theorem}\label{thm:trials}
Under (A1)--(A3) and (D), the parameters satisfy $s\geqslant1$, $0\leqslant v\leqslant H$ and either $v>s$ or $\mu_v\geqslant 2T-d+1$. The complete list $\llist_{T,H}(y;\RR)$ can be found with at most $\binom{p-H+v}{v}$ trials. For $v\leqslant s$, each trial uses at most one call. For $v>s$, each trial uses one restriction inversion and no call. The list satisfies
\begin{equation}\label{eq:list}
             |\llist_{T,H}(y;\RR)|\binom Hv\leqslant\binom pv.
\end{equation}
If $2T-\nu_H\leqslant d-1$, such a $v$ always exists and the list contains at most one word. If $2H>p+s$, a single decoding call on the retained coordinates suffices at every global rank.
\end{theorem}
\begin{IEEEproof}
Every $(p-H+v)$-subset of $P$ contains at least $v$ correct indices for each candidate. The decoder tests all $v$-subsets $J$ of one such set. For $v\leqslant s$, a trial rejects $J$ if $a_J>T$. Otherwise it lifts $(\widehat c_i)_{i\in J}$ to $C$. Indeed, (D) gives $\dim_E D_i\leqslant r$, and Theorem~\ref{thm:shorten}(\ref{short:iii}) gives $\dim_E C_i=r$. Thus $C_i=D_i$, and restriction to $J$ is onto $\prod_{i\in J}C_i$. The bound $a_J\geqslant\mu_v$ gives $2(T-a_J)+K-vR+a_J\leqslant n-vR$. Theorem~\ref{thm:trusted-radius} recovers $c$ for $J\subseteq\Ic(c)$, including ordinary decoding for $v=0$. For $v>s$ any consistent restriction determines a unique word. After exact left division when required, a trial accepts $c$ precisely when $c\in\llist_{T,H}(y;\RR)$ and $J\subseteq\Ic(c)$. The decoder discards duplicates.

Uniqueness for known restrictions or injectivity prevents two candidates from sharing a $v$-subset. Counting at least $\binom Hv$ subsets per candidate proves~\eqref{eq:list}. Under~\eqref{eq:intro}, $v=H$ works by~\eqref{eq:nu-bounds} and Theorem~\ref{thm:observed} gives uniqueness, proving Theorem~\ref{thm:introA}.

If $2H>p+s$, we concatenate the $p$ local outputs. They differ from the transmitted puncture by rank at most $(p-H)R$. Since $2(p-H)R\leqslant (p-s-1)R\leqslant pR-K$, one call in $\Gab_K(\beta|_{\Gamma_P})$ at radius $(p-H)R$ recovers the polynomial. Evaluation at all positions and verification complete the decoding.
\end{IEEEproof}

If $\mu_1\geqslant2T-d+1$, at most $p-H+1$ single-block trials recover a list of size at most $\lfloor p/H\rfloor$, hence at most two for $H=p/2$. Its size decides uniqueness without computing $\nu_H$. For $s=0$ a single correct restriction determines the polynomial.

For fixed $v$ the search, including computation of $\mu_v$, is polynomial after local decoding. For fixed $2\leqslant v\leqslant \iota\leqslant s$ satisfying the threshold, we partition $P$ into $k_{\rm part}=\lfloor(H-1)/(v-1)\rfloor$ nearly equal parts. Some part contains at least $v$ indices from $\Ic(c)$ since $k_{\rm part}(v-1)<H$. Writing $H-1=k_{\rm part}(v-1)+r_{\rm part}$ with $r_{\rm part}\leqslant v-2$ gives $p\leqslant2H-v=2k_{\rm part}(v-1)+2r_{\rm part}+2-v\leqslant k_{\rm part}(3v-4)$. Testing within parts thus takes at most $k_{\rm part}\binom{3v-4}v$ trials.

Given a message basis, dense linear algebra and polynomial arithmetic need $O(n^3)$ operations in $E$ per trial, including restriction inversion. Frobenius and its inverse count as one operation. For $v\leqslant s$ and $a_J\leqslant T$, the call uses length $L_J$, dimension $K_J+a_J$ and radius $T-a_J$ under the hypotheses of Theorem~\ref{thm:trials}. Rank tests cost $O(Mn^2)$ operations in $F$. Agreement and duplicate checks use $O(pR)$ and at most $n|\llist_{T,H}(y;\RR)|$ symbol comparisons per word.
\begin{example}\label{ex:two}
In the construction of Section~\ref{sec:instances}, $\ell=3$, $R=3$ and $r=b=s=1$ give $d=6$ and $u=1$. By Lemma~\ref{lem:zero} and linearity, there is a word $\delta$ vanishing on the first block with six independent entries $(\alpha_1,\ldots,\alpha_6)$ on the other two. The received word is $y=(0,0,0\,|\,\alpha_1,0,0\,|\,\alpha_4,\alpha_5,0)$.

All three local decoders return a word, so $P_{\rm dec}(y)=\{1,2,3\}$. We retain exactly $P=\{2,3\}$. Then $\widehat c_2=0$ and $\widehat c_3=\delta|_{\Gamma_3}$. The spaces $A_2=F\alpha_1$ and $A_3=F\alpha_6$ are distinct lines. Both $0$ and $\delta$ have error rank three. For $H=1$ and $T=3$ we have $\mu_1=1$, $2T-\mu_1=d-1$ and $\nu_1=0$. Thus \eqref{eq:list} with $v=1$ gives $|\llist_{3,1}(y;\RR)|\leqslant2$, attained by these two words. For $q=2,M=9$, enumeration of all $2^{18}$ codewords gave the same list. Including the first block would give $A_1=0$ and $\mu_1=0$. The hypothesis for $v=1$ would then fail.
\end{example}

\subsection{Projection on all coordinates}\label{subsec:baseline}
For an $F$-subspace $B\subseteq E$, the linear map $x\mapsto I_B(x)$ factors as the canonical projection $\pi_B:E\to E/B$ followed by the injection $x+B\mapsto I_B(x)$. The representation $I_B:E\to E$ need not be idempotent.
For $\dim B\leqslant d-1$, applying $I_B$ to all coordinates sends the codeword to $\ev_\beta(I_B\circ f)\in\Gab_{K+\dim B}(\beta)$. The ambient code has radius $\tau_B=\tau_{\rm Gab}(n,K+\dim B)=\lfloor(d-1-\dim B)/2\rfloor$. In particular, $\tau_{\{0\}}=\tau$. The projected error has rank $\rk I_B(y-c)=t-\dim(\Err\cap B)$. The criterion $\rk I_B(y-c)\leqslant\tau_B$ from the known-value bound~\cite[Thm.~11]{Network} is equivalent to
\begin{equation}\label{eq:one-projection}
       2\dim(\Err\cap B)-\dim B\ \geqslant\ 2t-d+1.
\end{equation}
Under \eqref{eq:one-projection}, bounded-distance decoding recovers $I_B\circ f$. Exact left division by $I_B$ then recovers $f$. The decoder accepts the resulting word if it belongs to $\llist_{T,H}(y;\RR)$. For $B=A_P$ every candidate satisfies $\dim(\Err\cap B)\geqslant\mu_H$. If a candidate exists then $T\geqslant\mu_H$. The sufficient condition $2T-2\mu_H+a_P\leqslant d-1$ gives $a_P\leqslant d-1-2(T-\mu_H)\leqslant d-1$, as required.

\begin{example}\label{sec:example}
In Section~\ref{sec:instances} the parameters $s\geqslant4$, $\ell=s+2$, $R=s-1$, $r=b=R-2$ and $M=\ell R$ give $d=s+2$ and $u=1$. Here $P=[\ell]$ and $H=s+1$. If the $A_i$ are lines and any $s$ are independent, then $\nu_H\geqslant s$. Theorem~\ref{thm:observed} gives uniqueness through $s=d-2$, compared with $\lfloor(s+1)/2\rfloor$ from distance alone. The ambiguity in Corollary~\ref{cor:independent} also satisfies these conditions and occurs at $s+1$.

A minimum word vanishes on $s$ blocks and on $b-1$ positions of another block by Lemma~\ref{lem:zero} and linearity. The transmitted word is zero. In the partially zero block, we add $\alpha$ outside the span of the three nonzero entries to one of them. The local decoder returns the minimum word's nonzero restriction with residual line $F\alpha$. The three altered entries span a space $Z_3$ excluding $\alpha$. An $s$-dimensional extension $Z_s$ of $Z_3$ still excluding $\alpha$ exists since $M>s$. One error per remaining block supplies the vectors of a basis of $Z_s$ and their sum. These $s+1$ blocks decode to zero. Any $s$ residual lines are independent and the total rank is $s$. Since $a_P=s+1$, the kernel $A_P$ also suffices by \eqref{eq:one-projection}.
\end{example}

\section{The minimum number of projections}\label{sec:separation}
\subsection{Evaluation code, projection criterion and fixed observations}\label{sec:instances}
For $R\mid M$ and $n=\ell R\leqslant M$, the field $G_R=\mathbb F_{q^R}$ is contained in $E$. The elements $\omega_1,\ldots,\omega_\ell\in E$ are independent over $G_R$, and $(\upsilon_j)_{j=1}^R$ is an $F$-basis of $G_R$. We use $W_i=\omega_i G_R$, $\beta_{i,j}=\omega_i \upsilon_j$ and $\gamma_{i,j}=\upsilon_j$. The message space has the following basis from Chen~\cite[Theorem~2.2, (15)]{Chen}.
\begin{equation}\label{eq:inst-poly}
 \{X^{q^{\nu R+j}}:0\leqslant\nu<s,\ 0\leqslant j<r\}
 \ \cup\ \{X^{q^{sR+j}}:0\leqslant j<b\}.
\end{equation}
The $sr+b$ monomials have distinct $q$-degrees below $K$. For $x\in G_R$ one has $(\omega_i x)^{q^{\nu R+j}}=\omega_i^{q^{\nu R+j}}x^{q^j}$. Thus (A1)--(A3) and (D) hold with local components $\Gab_r(\gamma_i)$.
For $n\mid M$ and $r\mid k$, suitable evaluation points give the code in~\cite[Construction~1]{KadhePreprint}. Our family has $n=M$ and $r\mid k$. The new results concern decoding from partial local information.

\begin{table}[!tbp]
\centering\small
\caption{Projection and timing notation.}\label{tab:projnotation}
\begin{tabular}{@{}p{.259\linewidth}p{.695\linewidth}@{}}\toprule
Symbol & Meaning\\\midrule
$g_B,\tau_B,\lambda_B$ & Subspace expression, decoding radius and excess in \eqref{eq:gain}--\eqref{eq:loss}.\\
$\mathcal K,\mathcal B,\Lambda_m$ & Allowed kernels, selected family and value in \eqref{eq:minimax}.\\
$\Rad{m},m_*(T)$ & Largest covered rank bound and minimum number of kernels.\\
$\LL,G,h$ & Subfields of sizes $q^h,q^{6h}$ and scaling parameter.\\
$\xi_i,x_j,z_\alpha,\xb$ & Bases of $E$ over $G$, $G$ over $\LL$, $\LL$ over $F$ and $(x_jz_\alpha)_{j,\alpha}$ of $G$ over $F$.\\
$\RR_0,\rmap_i$ & Fixed observation and maps in Definition~\ref{def:R0}.\\
$U,W,\mathcal V$ & $A_1=A_2$, $A_P$ and minimal sums in \eqref{eq:four}.\\
$B_{\rm opt},B_{ij}$ & An optimal single kernel and $U+\LL\zeta_i+\LL\zeta_j$.\\
$\eta,a_0,k_0,Q$ & $2T-31h$, $M-T$, $T-3h$, $q^{\eta a_0}$.\\
$\mathcal K_i,\Pi_\eta,N_\eta,L_\eta$ & Kernel classes and bounds in Theorem~\ref{thm:minimax}(\ref{min:iv}).\\
$\mathcal W_{10},\mathcal J_{20}$ & Ten inputs and twenty inputs with distinct agreement triples.\\
$\PR,\SH$ & Orders $(U,A_3)$ and $(1,3,5,6)$.\\
$\varpi,\varpi_*$ & Sampling probability of $\mathcal J_{20}$ and threshold for equal means.\\
$\mathsf E_i,\Err_{i,j}$ & Random error space in Lemma~\ref{lem:incidence} and fixed error space in $\mathcal W_{10}$.\\
$\kappa,\bar\kappa,\delta_{\rm prob}$ & First kernel dimension, upper bound on its mean and upper bound on $\Pr\{\kappa\geqslant4h\}$.\\
$\qbin{n'}{j}$ & Number of $j$-dimensional subspaces of $F^{n'}$, equal to $\prod_{i=0}^{j-1}(q^{n'}-q^i)/(q^j-q^i)$.\\\bottomrule
\end{tabular}
\end{table}

For fixed $\RR,H,T$, the pairs $(y,c)$ range over $\ObsList(\RR)$. The set $\mathcal K$ consists of the $F$-subspaces of $E$ of dimension at most $d-1$. For $B\in\mathcal K$ and an $F$-subspace $V\subseteq E$ we define
\begin{align}
 g_B(V)&=2\dim(B\cap V)-\dim B,\label{eq:gain}\\
 \lambda_B(y,c)&=\rk I_B(y-c)-\tau_B
       =\left\lceil\frac{2t-d+1-g_B(\Err)}2\right\rceil.
       \label{eq:loss}
\end{align}

The signed difference $\lambda_B(y,c)$ is the excess of the projected error rank over $\tau_B$. For the subspace distance~\cite[Sec.~II]{GY} $d_{\rm S}(B,V)=\dim B+\dim V-2\dim(B\cap V)$, we have $g_B(V)=\dim V-d_{\rm S}(B,V)$.

By \eqref{eq:one-projection}, $B$ covers $(y,c)$ exactly when $\lambda_B(y,c)\leqslant0$. A nonempty family $\mathcal B\subseteq\mathcal K$ covers $\ObsList(\RR)$ if each pair is covered by some $B\in\mathcal B$. Selection uses only $C,\RR,H,T$. For $m\geqslant1$, the minimum worst-case excess is
\begin{equation}\label{eq:minimax}
 \Lambda_m(T)=\min_{\substack{\mathcal B\subseteq\mathcal K\\1\leqslant|\mathcal B|\leqslant m}}
 \ \max_{(y,c)\in\ObsList(\RR)}
       \ \min_{B\in\mathcal B} \lambda_B(y,c).
\end{equation}
For fixed $\RR,H$ and nonnegative integer rank bounds, we set $\Rad{m}=\sup\{T:\Lambda_m(T)\leqslant0\}$ and $m_*(T)=\min\{m\geqslant1:\Lambda_m(T)\leqslant0\}$. A covering family is minimum if it has size $m_*(T)$. For the complete list, the decoder tries every kernel in a covering family, verifies the recovered words and discards duplicates. The lower bounds on $m_*(T)$ apply only to this coverage criterion.

Table~\ref{tab:projnotation} gives the notation. For a positive integer $h$ the parameters are
\begin{equation}\label{eq:family}
 \begin{gathered}
 \ell=11,\quad s=p=6,\quad H=3,\quad R=6h,\quad b=r=2h,\\
 n=M=66h,\quad K=38h,\quad k=14h,\quad d=28h+1,\quad u=2h.
 \end{gathered}
\end{equation}
Here $\LL=\mathbb F_{q^h}$ and $G=\mathbb F_{q^{6h}}$. The tower $F\subseteq\LL\subseteq G\subseteq E$ has successive bases $(z_\alpha)_{\alpha=1}^h$, $(x_j)_{j=1}^6$ and $(\xi_i)_{i=0}^{10}$, with $x_1=\xi_0=1$. The tuple $\xb=(x_j z_\alpha)_{j,\alpha}$ is ordered lexicographically. Block $i$ has evaluation points $\xi_{i-1}\xb$.

\begin{definition}\label{def:R0}
The retained set is $P=[6]$. The elements $\zeta_0,\ldots,\zeta_4\in G$ are independent over $\LL$. For $\alpha_0,\alpha_1\in G$, the tuple $[\alpha_0,\alpha_1]\in G^{6h}$ consists of $(\alpha_0 z_\alpha)_{\alpha=1}^h$, then $(\alpha_1 z_\alpha)_{\alpha=1}^h$, followed by $4h$ zeros. The observation $\RR_0$ prescribes
\begin{equation}\label{eq:record}
 (\rb_1,\rb_2,\rb_3,\rb_4,\rb_5,\rb_6)=
 ([\zeta_0,\zeta_4],[\zeta_0,\zeta_4],[\zeta_0,\zeta_1],[\zeta_0+\zeta_4,\zeta_1],[\zeta_0,\zeta_2],[\zeta_0,\zeta_3]).
\end{equation}
For $i\in P$, the $F$-linear map $\rmap_i:G\to G$ sends each entry of $\xb$ to the corresponding entry of $\rb_i$. For $\rb_i=[\alpha_0,\alpha_1]$ and $s_j\in\LL$, we have $\rmap_i(\sum_{j=1}^6 x_j s_j)=\alpha_0 s_1+\alpha_1 s_2$. Thus $\rmap_i$ is $\LL$-linear. Each block has rank $2h=u$. Local distance $4h+1$ gives $\widehat c_i=0$ for $i\in P$.
\end{definition}

The subspaces $U=\LL\zeta_0+\LL\zeta_4$ and $W=U+\LL\zeta_1+\LL\zeta_2+\LL\zeta_3$ have dimensions $2h$ and $5h$ over $F$. We have $A_1=A_2=U$ and $A_P=W$. The inclusion-minimal sums $A_J$ with $|J|=3$ form the family $\mathcal V$. We index the three sums of dimension $3h$ by $1,2,3$ and the sum of dimension $4h$ by $4$. Thus
\begin{equation}\label{eq:four}
 \mathcal V=\{V_1,V_2,V_3,V_4\},\quad
 V_i=U+\LL\zeta_i\ (1\leqslant i\leqslant3),\quad V_4=\LL\zeta_0+\LL\zeta_1+\LL\zeta_2+\LL\zeta_3.
\end{equation}
A triple meeting $\{1,2\}$ supplies $U$ and some $\LL\zeta_i$ with $1\leqslant i\leqslant3$. Every triple containing 3 and 4 supplies $V_1$. The two remaining triples $\{4,5,6\},\{3,5,6\}$ give $W,V_4$ respectively. The triples $\{1,2,j\}$ with $j=3,5,6$ attain $V_1,V_2,V_3$, respectively. We have $V_i\cap V_j=U$ for $1\leqslant i<j\leqslant3$ and $V_i\cap V_4=\LL\zeta_0+\LL\zeta_i$ for $1\leqslant i\leqslant3$. Hence $\mu_3=3h$ and $\nu_3=2h$. The common intersection is $\LL\zeta_0$, of dimension $h=2\mu_3-a_P$.

For $\lfloor31h/2\rfloor<T\leqslant16h$ we use $\eta=2T-31h$, $a_0=M-T$, $k_0=T-3h$ and $Q=q^{\eta a_0}$. Then $1\leqslant\eta\leqslant h$. The finite bounds use the quantities
\begin{equation}\label{eq:product}
\begin{aligned}
\Pi_\eta&=\prod_{j=0}^{\eta-1}(1-q^{j-k_0}), &\epsilon&=q^{-48h}+52q^{-22h},\\
N_\eta&=1+\left\lfloor\frac{Q(1-\epsilon)}{\Pi_\eta}\right\rfloor,
& L_\eta&=2+\left\lfloor\frac{3Q(1-q^{-48h})}{\Pi_\eta}\right\rfloor .
\end{aligned}
\end{equation}
For $i=1,2,3$, the class $\mathcal K_i$ consists of the $B\in\mathcal K$ satisfying
\begin{equation}\label{eq:forced-type}
 \dim B=3h+\eta,\qquad B\cap W=V_i.
\end{equation}
\begin{theorem}\label{thm:minimax}
For the code in \eqref{eq:family}, $q$ is any prime power, $h$ is a positive integer, $P=[6]$ and $H=3$. The received blocks vary in part (\ref{min:i}). Parts (\ref{min:ii})--(\ref{min:v}) use the single observation $\RR_0$ of Definition~\ref{def:R0}.
\begin{enumerate}
\renewcommand{\theenumi}{\roman{enumi}}\renewcommand{\labelenumi}{(\theenumi)}
\item\label{min:i} The uniform radius over observations with $\dim A_i=2h$ for all $i\in P$ is $\tau=14h$. It remains $14h$ if the $A_i$ form a direct sum and the lists are restricted to $c$ with $|\Ic_{\RR}(c)|=3$. For the family with $\dim A_i=2h$ for all $i\in P$ and $\nu_3\geqslant2h$, the uniform radius with $|\Ic_{\RR}(c)|\geqslant3$ is $15h$.
\item\label{min:ii} For $\RR_0$ and $14h\leqslant T\leqslant16h$, the exact values for integers $1\leqslant m\leqslant(q-1)q^{38h-T}$ are
\begin{equation}\label{eq:profile}
 \Lambda_m(T)=T-\Rad{m},\qquad
 \Rad{m}=\begin{cases}
 14h+\lfloor3h/4\rfloor,&m=1,\\
 15h,&2\leqslant m\leqslant3,\\
 15h+\lfloor h/2\rfloor,&4\leqslant m\leqslant (q-1)q^{38h-T}.
 \end{cases}
\end{equation}
At $T=15h$, four pairs in $\ObsFixed(\RR_0)$ force a minimum worst-case excess $\lceil h/4\rceil$ for one kernel. Any three pairs admit one covering kernel. Two kernels cover all pairs with minimum total dimension $4h$. Equality holds precisely for the unordered pairs $\{U,B\}$ with $B\subseteq V_4$ and $\dim B=2h$. Four $3h$-dimensional kernels recover the complete list of at most four words through $\Rad{4}$.
\item\label{min:iii} At $T=15h$, every triple occurs as $\Ic_{\RR_0}(c)$. The minimum number of preselected single-block shortenings is four. Shortening on $i$ imposes $c|_{\Gamma_i}=\widehat c_i$.
\item\label{min:iv} For $\Rad{4}<T\leqslant16h$, the minimum number of preselected kernels satisfies

\begin{equation}\label{eq:kernel-bounds}
 3Q+4\leqslant 1+3N_\eta<L_\eta\leqslant m_*(T)
 \leqslant 1+3\qbin{M-T+\eta}{\eta}.
\end{equation}

The classes $\mathcal K_1,\mathcal K_2,\mathcal K_3$ are disjoint. Every covering family has a kernel outside their union. Every minimum covering family $\mathcal B$ satisfies $|\mathcal B\cap\mathcal K_i|\geqslant N_\eta$ for each $i$. In such a family each intersection has size $(1+O(q^{-1}))Q$, and $O(Q/q)$ kernels lie outside the union. The minimum values of $\max_{B\in\mathcal B}\dim B$ and $\max_{B\in\mathcal B}\dim((B+W)/W)$ over all covers are $3h+\eta$ and $\eta$, respectively. Uniformly in $h,T$, $m_*(T)=\Theta(Q)$ and
\begin{equation}\label{eq:leading-term}
 m_*(T)=(3+O(q^{-1}))Q\qquad(q\to\infty).
\end{equation}
\item\label{min:v} A single completion of $\RR_0$ admits candidates of ranks $15h$ and $16h$ whose error spaces intersect in dimension $2h$. Consequently,
\begin{equation}\label{eq:fixed-gap}
             15h+1\leqslant\ObsGap\leqslant16h.
\end{equation}
In particular $\ObsGap=16$ for $h=1$.
\end{enumerate}
\end{theorem}

For $\RR_0$, the uniqueness radius is $\Unif(\{\RR_0\},3)=\ObsGap-1$. The radius $\Rad{m}$ concerns coverage of all candidates, even when the list contains several words.

\begin{IEEEproof}[Proof of Theorem~\ref{thm:minimax}(\ref{min:i})]
The vectors $\xi_6,\ldots,\xi_{10}$ and $\sum_{i=0}^5\xi_i$ span a six-dimensional $G$-space. Its monic annihilator $f$ is $q^{6h}$-linearized by Lemma~\ref{lem:roots} over $G$.
Its exponent indices lie in $\{0,6h,\ldots,36h\}$. Thus $\delta=\ev_\beta(f)\in C$ vanishes on the last five blocks. By the kernel of $f$, the elements $\theta_i=f(\xi_{i-1})$ for $1\leqslant i\leqslant6$ have just one $G$-relation up to scaling, $\sum_i\theta_i=0$. Hence $\langle\delta\rangle$ has dimension $30h$ and is the direct sum of $Z^{(j)}=x_j\operatorname{span}_{\LL}(\theta_1,\ldots,\theta_5)$ for $1\leqslant j\leqslant6$.
For each $j$, the vectors $\chi_i=x_j\theta_i$ have the sole relation $\sum_i\chi_i=0$. We construct complementary $\LL$-linear projections $\mathsf P^{(0)},\mathsf P^{(1)}$. For $j=1,2,3$, the projection $\mathsf P^{(1)}$ fixes $\chi_1,\chi_2,\chi_3$. The triples $(i_1,i_2,i_3)$ are $(4,5,6),(5,6,4),(6,4,5)$ respectively. The remaining images are
\[
 \mathsf P^{(1)} \chi_{i_1}=0,\qquad \mathsf P^{(1)} \chi_{i_2}=\chi_1,\qquad
 \mathsf P^{(1)} \chi_{i_3}=-2\chi_1-\chi_2-\chi_3,\qquad \mathsf P^{(0)}=\mathrm{id}-\mathsf P^{(1)}.
\]
The images sum to zero. Thus $\mathsf P^{(1)}$ is well defined and fixes its three-dimensional image. The two nonzero images of $\chi_4,\chi_5,\chi_6$ have $\chi_2$-coefficients zero and $-1$, hence are independent even in characteristic two. None of the three vectors lies in the fixed space, so $\mathsf P^{(0)}$ is nonzero on each and has rank two. For $j=4,5,6$ we interchange the two projections and the roles of $(1,2,3)$ and $(4,5,6)$. Then $\mathsf P^{(0)}$ fixes $\chi_4,\chi_5,\chi_6$, with ordered triples $(1,2,3),(2,3,1),(3,1,2)$.

For $y=\mathsf P^{(0)}\delta$ the errors relative to $0,\delta$ are $\mathsf P^{(0)}\delta,-\mathsf P^{(1)}\delta$. They have rank $15h$ and block ranks $h(2,2,2,6,6,6)$ and $h(6,6,6,2,2,2)$ on $P$.
For $i\leqslant3$, $\mathsf P^{(0)}\chi_i$ is nonzero in exactly two summands $Z^{(j)}$, whereas $\mathsf P^{(1)}\chi_i$ is nonzero in all six. The counts reverse for $i\geqslant4$. The local outputs are zero on the first three blocks and $\delta|_{\Gamma_i}$ on the next three. The two residual directions in each $Z^{(j)}$ are independent. Hence the six residual spaces form a direct sum, $\mu_3=6h$ and $\nu_3=0$.

The two images are complementary. Each contains a $6h$-space spanned by its three correct residuals. For $i,j\geqslant0$ with $i+j\leqslant2h-1$ we take $\mathcal N_0,\mathcal N_1$ of dimensions $i,j$ in the respective images. Each meets the corresponding residual span only at zero. Applying $I_{\mathcal N}$ for $\mathcal N=\mathcal N_0\oplus \mathcal N_1$ to $y,\delta$ preserves the residual direct sum. The message $I_{\mathcal N}\circ f$ has exponent indices $6h\nu+\alpha$ with $0\leqslant\nu\leqslant6$ and $0\leqslant\alpha<2h$, allowed by \eqref{eq:inst-poly}. The new error ranks are $15h-i,15h-j$. Each rank-$6h$ block retains rank at least $6h-(2h-1)>2h$. For $(i,j)=(h,h-1)$ the error ranks are $14h,14h+1$ and the difference rank is $30h-\dim\mathcal N=28h+1$.

Distance gives uniqueness through $14h$. For $\nu_3\geqslant2h$, Theorem~\ref{thm:sharp-observed} with $a=u$ and $p=s<\ell$ gives radius $15h$. Its converse attains ranks $15h,15h+1$ with six equal $2h$-spaces, hence with a different observation from $\RR_0$.
\end{IEEEproof}

\subsection{Attainable error spaces and optimality for small lists}
\begin{lemma}\label{lem:simultaneous}
For $14h\leqslant T\leqslant16h$, we consider any nonempty $\mathcal B\subseteq\mathcal K$ satisfying
\begin{equation}\label{eq:line-budget}
 (q^T-q^{3h})\sum_{B\in\mathcal B}q^{\dim B}<(q-1)q^{66h}.
\end{equation}
In particular, $|\mathcal B|\leqslant(q-1)q^{38h-T}$ suffices since $\dim B\leqslant28h$. For each $V'\in\mathcal V$ some $(y,c)\in\ObsFixed(\RR_0)$ has $t_c=T$, $V'\subseteq\Err$ and
\begin{equation}\label{eq:all-kernels-match}
               \Err\cap B=V'\cap B\qquad(B\in\mathcal B).
\end{equation}
Consequently
\begin{equation}\label{eq:four-reduction}
 \max_{(y,c)\in\ObsFixed(\RR_0)}\min_{B\in\mathcal B}\lambda_B(y,c)
  =T-14h-\left\lfloor
  \frac{\min_{V'\in\mathcal V}\max_{B\in\mathcal B}g_B(V')}{2}\right\rfloor.
\end{equation}
\end{lemma}
\begin{IEEEproof}
Theorem~\ref{thm:shorten} gives a surjection $C\to\Gab_{2h}(\xb)^6$ since $p=s=6$. For $\mathbf w_\nu\in\Gab_{2h}(\xb)$, an $E$-linear right inverse lifts $(-\mathbf w_\nu)_{\nu=1}^6$ to a word $c$. Its retained errors are $\rb_\nu+\mathbf w_\nu$. A nonzero $\mathbf w_\nu$ gives rank at least $4h+1-2h>u$, so $\Ic(c)=\{\nu\in P:\mathbf w_\nu=0\}$.

The construction uses $W\oplus Z$, where $Z=\xi_1G+\xi_2G+\xi_3\LL$ has dimension $13h$. For $\sigma_0=\max(0,15h-T)\leqslant h$, any subspace $\mathcal N\subseteq x_3\LL$ of dimension $\sigma_0$ lies in every $\ker\rmap_\nu$. The local word $\mathbf u=I_{\mathcal N}(\xb)$ has entries in $G$ by the annihilator recurrence and rank $6h-\sigma_0$.

For $V'=V_i$ with $1\leqslant i\leqslant3$, the blocks with $A_\nu\subseteq V'$ receive $\mathbf w_\nu=0$. The zero sets for $i=1,2,3$ are $\{1,2,3,4\}$, $\{1,2,5\}$ and $\{1,2,6\}$, respectively. Each remaining block contributes one of the two directions $\LL\zeta_j$ with $j\ne i$. The smaller $j$ receives $\xi_1\mathbf u$ and the larger $\xi_2\xb$. In particular $\mathbf w_3=\mathbf w_4$ and $\rb_4-\rb_3$ has entries in $U$. Modulo $V'$ the two contributions have dimensions at most $6h-\sigma_0$ and $6h$, by vanishing on $\mathcal N$ for the first. Projection modulo $W$ attains both in independent $G$-lines. The rank is $15h-\sigma_0$ and the intersection with $W$ is $V'$.

For $V'=V_4$ we use $\mathbf w_3=\mathbf w_5=\mathbf w_6=0$, $\mathbf w_1=\mathbf w_2=\xi_1\mathbf u$ and $\mathbf w_4=\xi_2(\xb^{q^h}-x_2^{q^h-1}\xb)$. The last polynomial has kernel $x_2\LL$, which $\rmap_4$ maps into $\LL\zeta_1\subset V_4$. Modulo $V_4$ the identical first two blocks contribute at most $6h-\sigma_0$ dimensions together and block 4 at most $5h$. Again both bounds hold with equality modulo $W$. The rank is $4h+(6h-\sigma_0)+5h=15h-\sigma_0$. In either case the unobserved errors can supply $\max(0,T-15h)$ independent values in $\xi_3\LL$, with zeros elsewhere.

The resulting space $V$ has dimension $T$ and $V\cap W=V'$. For $\alpha\in E$ define $\varphi_\alpha:W\oplus Z\to E$ by $\varphi_\alpha(w+z)=w+\alpha z$. If $w+z\in V\setminus V'$, then $z\ne0$. Exactly $q^{\dim B}$ scalars send it into $B$. All nonzero vectors on its $F$-line exclude the same scalars. There are $(q^T-q^{\dim V'})/(q-1)$ such lines. By \eqref{eq:line-budget} and $\dim V'\geqslant3h$, their union excludes fewer than $q^{66h}$ scalars over all $B$. For any remaining $\alpha$, the map fixes $V'$ and sends $V\setminus V'$ outside every $B$. It is injective on $V$ since $0\in B$. Also $\alpha\ne0$ since $T>\dim W$. Lifting $(-\alpha\mathbf w_\nu)_\nu$ and scaling the unobserved errors realizes $\varphi_\alpha(V)$ with the same $\RR_0$. This proves \eqref{eq:all-kernels-match}.

Every candidate has $\Err\supseteq V'$ for some $V'\in\mathcal V$. Monotonicity of $g_B$ under inclusion and $t\leqslant T$ give the upper bound in \eqref{eq:four-reduction}. Equality follows from \eqref{eq:all-kernels-match} for a minimizing $V'$. Proposition~\ref{Full-prop:affine-family} gives a related reduction for general $E$-linear codes.
\end{IEEEproof}

\begin{IEEEproof}[Proof of Theorem~\ref{thm:minimax}(\ref{min:ii}) and (\ref{min:iii})]
\emph{One kernel.}
For $h_0=\lceil h/2\rceil$ and any $h_0$-dimensional $F$-subspace $\LL_0$ of $\LL$, we use the kernel $B_{\rm opt}=U+\LL_0\zeta_1+\LL_0\zeta_2+\LL_0\zeta_3$. Its dimension is $2h+3h_0$. We have $g_{B_{\rm opt}}(V_i)=2h-h_0$ for $1\leqslant i\leqslant3$ and $g_{B_{\rm opt}}(V_4)=3h_0$. Their minimum is $\lfloor3h/2\rfloor$.

At $T=15h$ the construction in Lemma~\ref{lem:simultaneous} before scaling gives ten pairs. For $1\leqslant i,j\leqslant3$, we use $(\xi_{2j-1},\xi_{2j})$ in place of $(\xi_1,\xi_2)$ in the construction for $V_i$. The resulting error space is $\Err_{i,j}$. The tenth space $\Err_*$ is the original one for $V_4$. These spaces differ in their intersections with $W$ or their images modulo $W$. By uniqueness, different error spaces here require distinct received words.

For any permutation $\sigma$ of $\{1,2,3\}$ we use the four spaces $\Err^\sigma_i=\Err_{i,\sigma(i)}$ for $i=1,2,3$ and $\Err^\sigma_4=\Err_*$. For example, the identity permutation selects inputs 1, 5, 9 and 10 in the ordering used for the measurements. For any $B$, we write $\kappa_W=\dim(B\cap W)$, $\kappa_U=\dim(B\cap U)$, and $\kappa_i=\dim(B\cap \Err^\sigma_i\cap W)$ for $1\leqslant i\leqslant4$. The spaces $B\cap\Err^\sigma_i\cap W$ for $1\leqslant i\leqslant3$ have common subspace $B\cap U$ and independent images modulo $U$. For $i=4$, $V_4\cap U=\LL\zeta_0$. Hence $\sum_{i=1}^3 \kappa_i\leqslant \kappa_W+2\kappa_U,\  \kappa_4\leqslant \kappa_W-\kappa_U+h.$ Modulo $W$, the first three error spaces lie in three independent pairs of $G$-lines. The images of $B\cap \Err^\sigma_i$ for $i\leqslant3$ thus have total dimension at most $\dim B-\kappa_W$. The fourth image separately has dimension at most $\dim B-\kappa_W$, even if it meets the first three. Consequently

\[
 \sum_{i=1}^4\dim(B\cap \Err^\sigma_i)\leqslant 2\dim B+\kappa_U+h,\qquad
 \sum_{i=1}^4 g_B(\Err^\sigma_i)\leqslant2\kappa_U+2h\leqslant6h.
\]
Hence $\min_i g_B(\Err^\sigma_i)\leqslant\lfloor3h/2\rfloor$. Containment gives the same upper bound for $\min_{V'\in\mathcal V}g_B(V')$. Thus $B_{\rm opt}$ is optimal on both collections, and~\eqref{eq:four-reduction} gives $\Rad{1}$ in~\eqref{eq:profile}. In particular the four pairs force excess $h-\lfloor3h/4\rfloor=\lceil h/4\rceil$.

Conversely, each error space of at most three given pairs contains a member of $\mathcal V$. We choose one such member per pair. If $V_4$ is absent, $U$ suffices. Otherwise at most two distinct members of $\{V_1,V_2,V_3\}$ occur. Their indices lie in some $\{i,j\}$ with $1\leqslant i<j\leqslant3$ and we use $B_{ij}=U+\LL\zeta_i+\LL\zeta_j$. This $4h$-dimensional kernel meets each of $V_i,V_j,V_4$ in dimension $3h$. In either case $g_B(V)\geqslant2h$ for each chosen space $V$. This proves the minimality of four.

\emph{Two, three and four or more kernels.}
We use $U=A_1$ and $A_3=\LL\zeta_0+\LL\zeta_1$ as kernels. Of the twenty sums $A_J$ with $|J|=3$, only $A_{\{3,5,6\}}$ fails to contain $U$. That sum contains $A_3$. Both kernels have dimension $2h$, so at rank $15h$ at least one projected error has rank at most $13h$, the ambient radius.

Distinct $V',V''\in\mathcal V$ satisfy $g_B(V')+g_B(V'')\leqslant2\dim(B\cap V'\cap V'')\leqslant4h$ by the dimension formula.
For a fixed $B$, at most one member $V$ of $\mathcal V$ satisfies $g_B(V)>2h$. Thus even three kernels cannot give a minimum greater than $2h$. In a covering pair each must give some member a value $\geqslant2h$, so $g_B\leqslant \dim B$ forces total dimension $\geqslant4h$. At equality coverage requires containment. One kernel is contained in two of $V_1,V_2,V_3$, hence equals $U$. The other can be any $2h$-space in $V_4$.

For $m\geqslant4$, $V_1,V_2,V_3$ and any $3h$-space in $V_4$ attain $3h$, optimal since $g_B(V_i)\leqslant3h$ for $i\leqslant3$. Each call returns at most one word, proving the list bound. Substitution in \eqref{eq:four-reduction} gives the stated excess throughout the range of \eqref{eq:profile}. For $m\leqslant(q-1)q^{22h}$ this range includes all $14h\leqslant T\leqslant16h$. Each proposed radius and its successor belong to this interval. Monotonicity in $T$ proves the radius formula for these $m$. The remaining radii follow after part (\ref{min:iv}).

\emph{Single-block shortening.}
For any triple $J$ we use the lift with $\mathbf w_\nu=0$ on $J$ and $\mathbf w_\nu=\xi_1\xb$ elsewhere on $P$. The retained errors lie in $W+\xi_1G$, of dimension $11h$. Each incorrect block has rank $6h$ by projection modulo $G$. The remaining $30h$ positions suffice to increase the rank to $15h$ by adding independent values. Thus every triple occurs as the exact set $\Ic(c)$. Any three prescribed indices are disjoint from some such triple. On that input no tested restriction extends to $c$. Any four indices meet every triple, and $\mu_1=2h$ allows Theorem~\ref{thm:trials} with $v=1$.
\end{IEEEproof}

\subsection{The number of kernels and the first ambiguity}\label{sec:many}
Throughout the count, $\Rad{4}<T\leqslant16h$, so $\eta=2T-31h$ lies in $[1,h]$. For a rank-$T$ error, \eqref{eq:one-projection} requires $g_B(\Err)\geqslant 3h+\eta$. We use \eqref{eq:product}.

\begin{lemma}\label{lem:incidence}
For each $i=1,2,3$, there exists a distribution on pairs $(y,c)$ with $y$ completing $\RR_0$ and $c\in C$. For $\mathsf E_i=\langle y-c\rangle$, there is an event $\mathcal H_i$ of probability greater than $1-q^{-48h}$. On $\mathcal H_i$ the pair belongs to $\ObsFixed(\RR_0)$, $\dim\mathsf E_i=T$ and $\mathsf E_i\cap W=V_i$. For a fixed kernel $B$ of dimension at most $28h$, the probability $\varrho_i(B)=\Pr\{\mathcal H_i\ \text{and}\ g_B(\mathsf E_i)\geqslant 3h+\eta\}$ satisfies
\begin{equation}\label{eq:joint-prob}
 Q\varrho_i(B)\leqslant
 \begin{cases}
 \Pi_\eta,& \dim B=3h+\eta,\ B\cap W=V_i,\\
 4q^{-22h},&\text{otherwise}.
 \end{cases}
\end{equation}
\end{lemma}
\begin{IEEEproof}
\emph{Distribution of errors.}
For $V'=V_i$ we retain the zero words of Lemma~\ref{lem:simultaneous}. The two assignments outside the zero blocks are replaced by evaluations $f_1(\xb),f_2(\xb)$ of random polynomials in $\mathcal P_{<2h}$. There are $n_{\rm add}=T-15h$ additional errors $e'_j$ at distinct unobserved coordinates, and zero errors on the remaining coordinates. All coefficients of $f_1,f_2$ and the $e'_j$ are independent and uniform in $E$.

On $\Gamma_P$, the errors on the blocks assigned zero words span $V'$. Blocks 3 and 4 use the same word and differ by entries in $U\subseteq V'$. For $\nu=1,2$, the map $\rmap'_\nu$ is $\rmap_j$ for any representative block $j$ assigned $f_\nu(\xb)$. This choice does not affect the image modulo $V'$. Thus $\mathsf E_i=V'+\psi(\mathcal X)$ for the $F$-linear map $\psi:\mathcal X\to E$ given by
\begin{equation}\label{eq:randommap}
 \begin{split}
 \mathcal X&=G^2\oplus F^{n_{\rm add}},\qquad k_0=\dim\mathcal X=T-3h,\\
 \psi(\alpha_1,\alpha_2,\mathbf s)&=\rmap'_1(\alpha_1)+f_1(\alpha_1)+\rmap'_2(\alpha_2)+f_2(\alpha_2)+\sum_{j=1}^{n_{\rm add}}s_j e'_j.
 \end{split}
\end{equation}
Here $\alpha_1,\alpha_2\in G$ and $\mathbf s=(s_1,\ldots,s_{n_{\rm add}})\in F^{n_{\rm add}}$.

\emph{Joint evaluations.}
For $1\leqslant r'\leqslant2h$, we take $r'$ inputs $(\alpha_{j,1},\alpha_{j,2},\mathbf s^{(j)})\in\mathcal X$ that are independent over $F$. For $\nu=1,2$, a basis of $\langle\alpha_{1,\nu},\ldots,\alpha_{r',\nu}\rangle$ determines a matrix $X_\nu$ over $F$. Its $j$th row consists of the coordinates of $\alpha_{j,\nu}$ in that basis. The $j$th row of $X_3$ is $\mathbf s^{(j)}$. Thus $[X_1\ X_2\ X_3]$ has row rank $r'$ over $F$ and over $E$.

For $\nu=1,2$, the matrix $(\alpha_{j,\nu}^{q^{j'}})_{1\leqslant j\leqslant r',\,0\leqslant j'<2h}$ is $X_\nu$ times the Moore matrix of the chosen basis. The Moore matrix has at most $r'\leqslant2h$ rows. For a nonempty basis, its leftmost square submatrix is nonsingular by Lemma~\ref{lem:roots} over $F$. An empty basis gives a zero evaluation matrix. The two evaluation matrices therefore have column spaces $\operatorname{col}_E X_1$ and $\operatorname{col}_E X_2$. With $X_3$ appended, the map from the random coefficients to $E^{r'}$ is surjective. The fixed residuals only translate its output. The images under $\psi$ are jointly uniform in $E^{r'}$.

The event $\mathcal H_i$ is injectivity of $\psi$ modulo $W$. Applying the one-vector case to each nonzero vector gives $\Pr(\mathcal H_i^c)\leqslant(q^{k_0}-1)q^{5h-M}<q^{T+2h-M}\leqslant q^{-48h}.$ On $\mathcal H_i$ the error has rank $3h+k_0=T$ and intersects $W$ in $V'$. The probability bound uses unconditional joint uniformity only.

\emph{Intersection required for success.}
We write $\overline B=(B+V')/V'$. The quotient dimensions are $\rho_B=\dim\overline B$ and $\rho_{V'}=\dim((B+V')/B)=3h-\dim(B\cap V')$. The map $\overline\psi$ is $\psi$ modulo $V'$. On $\mathcal H_i$, $\overline\psi$ is injective. If $s_0=\dim(\overline B\cap\overline\psi(\mathcal X))$, then
\[
 \dim(B\cap\mathsf E_i)=3h-\rho_{V'}+s_0,\qquad
 g_B(\mathsf E_i)=3h-\rho_{V'}-\rho_B+2s_0.
\]
In fact $V'\subseteq\mathsf E_i$, so every common coset has a representative in $B\cap\mathsf E_i$. Success requires $s_0\geqslant r_0=\left\lceil(\rho_B+\rho_{V'}+\eta)/2\right\rceil$. If $r_0>\min(\rho_B,k_0)$ then $\varrho_i(B)=0$. Otherwise $\rho_B\geqslant \rho_{V'}+\eta$ and $r_0\geqslant\eta$.

\emph{Counting independent tuples.}
We write $D_r(z)=\prod_{j=0}^{r-1}(q^z-q^j)$. For $1\leqslant r'\leqslant\min(r_0,2h)$, we count ordered independent $r'$-tuples in $\mathcal X$ whose images modulo $V'$ are independent in $\overline B$. Joint uniformity gives expectation $D_{r'}(k_0)D_{r'}(\rho_B)q^{-r'(M-3h)}$. On $\mathcal H_i$ and success the count is at least $D_{r'}(r_0)$. Dividing and cancelling gives
\begin{equation}\label{eq:incidence-moment}
 \varrho_i(B)\leqslant \frac{\qbin{\rho_B}{r'}}{\qbin{r_0}{r'}}\,
 q^{-r'a_0}\prod_{j=0}^{r'-1}(1-q^{j-k_0}).
\end{equation}

If $r_0=\eta$, the inequalities $\rho_B\geqslant \rho_{V'}+\eta$ and $\rho_B+\rho_{V'}\leqslant\eta$ give $\rho_B=\eta$ and $\rho_{V'}=0$. Thus $V'\subseteq B$ and $\dim B=3h+\eta$. Coverage then requires $B\subseteq\mathsf E_i$, so $B\cap W=V'$ on $\mathcal H_i$. In \eqref{eq:incidence-moment} the choice $r'=\eta$ makes the ratio of Gaussian coefficients equal to one. The remaining product is exactly $\Pi_\eta$. This gives the first case of \eqref{eq:joint-prob}.
For $r_0>\eta$, we take $r'=\min(r_0,2h)$. The product formula gives $q^{r'(n'-r')}\leqslant\qbin{n'}{r'}\leqslant q^{r'(n'-r')}\prod_{j=1}^{r'}(1-q^{-j})^{-1}<4q^{r'(n'-r')}$ for $n'\geqslant r'$. Indeed $\prod_{j\geqslant1}(1-2^{-j})\geqslant(1/2)(3/4)(7/8)(1-\sum_{j\geqslant4}2^{-j})>1/4$. Hence $Q\varrho_i(B)\leqslant4q^{-\delta_{\rm exp}}$ with $\delta_{\rm exp}=r'(a_0-\rho_B+r_0)-\eta a_0$. For $r_0\leqslant2h$, $\rho_B\leqslant2r_0-\eta$ gives $\delta_{\rm exp}\geqslant(r_0-\eta)(a_0-r_0)\geqslant48h$. For $r_0>2h$, $\rho_B-r_0\leqslant r_0-\eta\leqslant k_0-\eta$. Thus $\delta_{\rm exp}\geqslant(2h-\eta)50h-2h(13h-\eta)\geqslant26h^2$.
In either case $\delta_{\rm exp}\geqslant22h$, which proves \eqref{eq:joint-prob}.
\end{IEEEproof}

\begin{IEEEproof}[Proof of Theorem~\ref{thm:minimax}(\ref{min:iv})]
\emph{Coverage and dimensions.}
Any $(3h+\eta)$-space in $V_4$ covers all errors containing $V_4$. Since $5h+\eta\leqslant T$, an $(M-T+\eta)$-space $Z_{\rm aux}$ disjoint from $W$ exists. The other kernels are $B=V_i\oplus Z'$ for $1\leqslant i\leqslant3$ and all $\eta$-spaces $Z'\subseteq Z_{\rm aux}$. This is the $q$-Tur\'an construction of~\cite[Lemma~4.8]{EV} in each $E/V_i$ at rank $T$. If $V_i\subseteq\Err$ and $\dim\Err=t\leqslant T$, then $\dim(Z_{\rm aux}\cap\Err)\geqslant\eta+t-T$. An $\eta$-space $Z'\subseteq Z_{\rm aux}$ can therefore contain $\max(0,\eta+t-T)$ independent vectors of the intersection. For this choice $g_B(\Err)\geqslant 3h-\eta+2\max(0,\eta+t-T)\geqslant 2t-28h.$ Hence the family covers every rank through $T$. All kernels have dimension $3h+\eta$ and use at most $\eta$ dimensions modulo $W$. On $\mathcal H_i$ in Lemma~\ref{lem:incidence}, $g_B(\mathsf E_i)$ is at most $\dim B$ and at most $\dim(B\cap\mathsf E_i)\leqslant3h+\dim((B+W)/W)$. Success requires $3h+\eta$, proving both optimality assertions.

\emph{Counting all kernels.}
For a covering family $\mathcal B$ of size $m$, we set $\mathcal B_i=\mathcal B\cap\mathcal K_i$ and $n_i=|\mathcal B_i|$ for $1\leqslant i\leqslant3$. The distinct intersections with $W$ in \eqref{eq:forced-type} make these classes disjoint. We write $n_{\rm rem}=m-\sum_i n_i$ and $\omega=4q^{-22h}$. If $B\in\mathcal B_j$ succeeds on $\mathcal H_i$, then $g_B(\mathsf E_i)\geqslant \dim B$, so $B\subseteq\mathsf E_i$. Thus $V_j\subseteq\mathsf E_i\cap W=V_i$ and $j=i$. Applying \eqref{eq:joint-prob} and summing the union bounds gives
\begin{equation}\label{eq:nistrict}
\begin{aligned}
 Q(1-q^{-48h})&<Q\Pr(\mathcal H_i)\leqslant n_i\Pi_\eta+n_{\rm rem}\omega,\\
 3Q(1-q^{-48h})&<(m-n_{\rm rem})\Pi_\eta+3n_{\rm rem}\omega .
\end{aligned}
\end{equation}
Lemma~\ref{lem:simultaneous} applied to $\{W\}$ gives an attainable rank-$T$ space $V$ with $V\cap W=V_4$. None of $V_1,V_2,V_3$ lies in $V_4$. Consequently no member of any $\mathcal B_i$ covers $V$, and $n_{\rm rem}\geqslant1$.

If $n_{\rm rem}\geqslant2$, then $\Pi_\eta\geqslant1-\sum_{j=0}^{\eta-1}q^{j-k_0}>1/2>6\omega$, since $k_0-\eta\geqslant12h$. Thus $3n_{\rm rem}\omega\leqslant(n_{\rm rem}-1)\Pi_\eta$.

If $n_{\rm rem}=1$, the sole remaining kernel is $B'$. Lemma~\ref{lem:simultaneous} applied only to $\{W,B'\}$ gives $V\cap W=V_4$ and $V\cap B'=V_4\cap B'$ for a rank-$T$ space $V$. Only $B'$ can cover $V$, so $g_{B'}(V_4)\geqslant3h+\eta$. On $\mathcal H_i$ the dimension formula gives $g_{B'}(V_4)+g_{B'}(\mathsf E_i)\leqslant 2\dim(V_4\cap\mathsf E_i)=2\dim(V_4\cap V_i)=4h.$ Hence $\varrho_i(B')=0$ for all $i$, and the term $3n_{\rm rem}\omega$ in \eqref{eq:nistrict} can be omitted. Both cases give $3Q(1-q^{-48h})<(m-1)\Pi_\eta$. Integrality yields $m\geqslant L_\eta$.

\emph{Minimum families.}
For $m=m_*(T)$, the Gaussian estimate in Lemma~\ref{lem:incidence} gives $m\leqslant1+12Q\leqslant13Q$. By \eqref{eq:nistrict}, $n_i>Q(1-\epsilon)/\Pi_\eta$ and hence $n_i\geqslant N_\eta$. Since $q^{-35h}+52q^{-9h}<1$, we have $\epsilon<q^{-13h}\leqslant q^{-k_0}\leqslant1-\Pi_\eta$. Thus $N_\eta\geqslant Q+1$. Replacing $\epsilon$ by $q^{-48h}$ increases $Q(1-\epsilon)/\Pi_\eta$ by $52Qq^{-22h}/\Pi_\eta\geqslant52q^{28h}$. This proves the strict inequality in \eqref{eq:kernel-bounds}.

The Gaussian coefficient divided by $Q$ in \eqref{eq:kernel-bounds} lies between one and $\prod_{j\geqslant1}(1-q^{-j})^{-1}=1+O(q^{-1})$, since $\sum_{j\geqslant1}q^{-j}=1/(q-1)$. The bounds give \eqref{eq:leading-term} uniformly. In a minimum family $n_i=(1+O(q^{-1}))Q$ for each $i$ and $n_{\rm rem}=O(Q/q)$.

Finally, every $m$ in \eqref{eq:profile} is at most $(q-1)q^{24h}$. At $T=\Rad{4}+1$ we have $\eta\geqslant1$ and $M-T\geqslant50h$. Hence $m_*(T)\geqslant3q^{50h}+4>m$ by \eqref{eq:kernel-bounds}. Four kernels suffice through $\Rad{4}$. Thus $\Rad{m}=\Rad{4}$ for all remaining $m$ in part (\ref{min:ii}).
\end{IEEEproof}

\begin{IEEEproof}[Proof of Theorem~\ref{thm:minimax}(\ref{min:v})]
Theorem~\ref{thm:observed} gives uniqueness at $15h$ since $\nu_3=2h$. We construct a single received word for the upper bound.

\emph{A map on the first block.}
The quotient map $\pi_4:G\to G/V_4$ is $\LL$-linear. For $\Phi_{\alpha_0,\alpha_1}(X)=\alpha_0 X+\alpha_1 X^{q^h}$, the map
\begin{equation}\label{eq:local-map}
 G^2\longrightarrow\Hom_{\LL}(G,G/V_4),\qquad
 (\alpha_0,\alpha_1)\longmapsto \pi_4\circ \Phi_{\alpha_0,\alpha_1}|_G
\end{equation}
is an isomorphism. Both dimensions over $\LL$ are twelve. A nonzero pair gives image dimension at least five on $G$ by Lemma~\ref{lem:roots} over $\LL$, whereas $\dim_{\LL}V_4=4$. Thus the map is injective.

The unique pair giving $\pi_4\circ\rmap_1$ defines $\Phi_{\alpha_0,\alpha_1}$, denoted by $\Phi_*$ here. Since $\rmap_1(x_2)=\zeta_4\notin V_4$, $\Phi_*\ne0$. Its image on $G$ lies in $V_4+\operatorname{im}\rmap_1=W$, of dimension five over $\LL$. Thus $\Phi_*(G)=W$. Its kernel on $G$ already has dimension $h$ over $F$. The $q$-degree bound $h$ precludes further roots in $E$.

\emph{A difference of rank $29h$.}
For $Z=\operatorname{span}_G(\xi_2,\xi_6,\ldots,\xi_{10})$, we have $\xi_0=1\notin Z$. Thus $\Psi=I_Z/I_Z(1)$ has $\Psi(1)=1$. Lemma~\ref{lem:roots} gives $\ker\Psi=Z$ and $q^{6h}$-degree six. Thus $\delta=\ev_\beta(\Phi_*\circ\Psi)$ vanishes on blocks $3,7,\ldots,11$. Its polynomial has exponent indices $6h\nu$ or $6h\nu+h$ with $0\leqslant\nu\leqslant6$, all allowed by \eqref{eq:inst-poly}.

The remaining basis vectors $\xi_0,\xi_1,\xi_3,\xi_4,\xi_5$ form a basis modulo $\ker\Psi$. Their images span five independent $G$-lines, the first equal to $G$. Any sum on these lines belonging to $\ker \Phi_*\subseteq G$ has its last four components zero. The images under $\Phi_*$ are therefore in direct sum over $F$, with dimensions $5h,6h,6h,6h,6h$. Hence $\rk\delta=29h$.

\emph{A common completion.}
The $q^{6h}$-linearized polynomial $\Psi_0$ of $q^{6h}$-degree at most five interpolates zero on $\xi_0,\ldots,\xi_3$ and $-\Psi$ on $\xi_4,\xi_5$. The six inputs are independent over $G$, so the Moore matrix is invertible. By \eqref{eq:inst-poly}, $c=\ev_\beta(\Phi_*\circ\Psi_0)$ and $c'=c+\delta$ belong to $C$. Their last five blocks coincide. The completion $y$ takes this common value there. On $P$ the symbols remain those of \eqref{eq:record}. Both polynomials and every received block define $\LL$-linear maps.

For $c$, $\Ic(c)=\{1,2,3,4\}$ contributes $V_1$. On blocks 5 and 6 the errors are $\rb_i+\delta|_{\Gamma_i}$. Modulo $W$ the blocks contribute $6h$ independent dimensions each. Thus $\rk(y-c)=3h+12h=15h$. For $c'$, $\Ic(c')=\{3,5,6\}$ contributes $V_4$. Block 1 adds nothing since $\rb_1-\Phi_*(\xb)$ has entries in $V_4$ by \eqref{eq:local-map}. Blocks 2 and 4 contribute independent $6h$-spaces modulo $W$. Hence $\rk(y-c')=4h+12h=16h$. The two error spaces contain $\LL\zeta_0+\LL\zeta_1$ in common. Their sum contains $\langle\delta\rangle$, of dimension $29h$. The intersection has dimension at most $15h+16h-29h=2h$, hence equals $\LL\zeta_0+\LL\zeta_1$.
\end{IEEEproof}

The basis $\beta$ identifies a completion $y$ with a unique $F$-linear map $Y:E\to E$ via $Y(\beta_j)=y_j$. Since $E=\bigoplus_{i=0}^{10}\xi_iG$, $Y$ is $\LL$-linear exactly when its restriction to each block space is $\LL$-linear.

\begin{corollary}\label{cor:linear-completion}
For \eqref{eq:family} with $\RR_0$ and $H=3$, the completions are restricted to $\LL$-linear $Y$. Every candidate of error rank $t<16h$ is the evaluation of an $\LL$-linear map. Its error rank is a multiple of $h$ and satisfies $t\leqslant15h$. The first rank bound admitting two candidates among these completions is $16h$ for every $h\geqslant1$.
\end{corollary}
\begin{IEEEproof}
For a candidate $c=\ev_\beta(f)$ with $t=\rk(y-c)<16h$, the image of $Y-f$ contains $A_J$ for a correct triple $J$. By \eqref{eq:four}, it contains a three-dimensional $\LL$-subspace $A$. By Lemma~\ref{lem:roots} over $\LL$, $I_A$ is $q^h$-linearized of $q^h$-degree three and $q$-degree $3h$. The map $P_f=I_A\circ(Y-f)$ has rank $t'=t-3h<13h$.

Every $F$-linear endomorphism of $E$ has a unique representation $\sum_{j=0}^{M-1}p_j X^{q^j}$ by interpolation. For an $\LL$-linear map only multiples of $h$ occur, by interpolation over $\LL$. The map $I_A\circ Y$ is $\LL$-linear, whereas $\deg_q(I_A\circ f)<41h$. Thus the coefficients of $P_f$ satisfy
\begin{equation}\label{eq:sparse-tail}
 p_j=0\qquad(41h\leqslant j<66h,\ h\nmid j).
\end{equation}

If $h\nmid t'$, then $t'=\lambda_0 h+r_{\rm rem}$ with $0<r_{\rm rem}<h$ and $0\leqslant\lambda_0\leqslant12$. A basis $(\vartheta_\nu)_{\nu=1}^{t'}$ of the image and the nondegenerate trace pairing give $P_f(x)=\sum_{\nu=1}^{t'} \vartheta_\nu\Tr_{E/F}(\vartheta'_\nu x)$. The $\vartheta'_\nu$ are independent over $F$ because the coordinate map onto $F^{t'}$ is surjective. The pairing is nondegenerate since the trace polynomial is nonzero of $q$-degree $M-1$ and multiplication by any nonzero element is bijective. In particular $p_j=\sum_\nu \vartheta_\nu (\vartheta'_\nu)^{q^j}$.

For $j_\alpha=41h+t'+\alpha h$ with $0\leqslant\alpha\leqslant\lambda_0$, we have $j_{\lambda_0}\leqslant65h+r_{\rm rem}<66h$. The matrix with rows $0\leqslant i<t'$ factors as
\begin{equation}\label{eq:moore-tail}
 \bigl(p_{j_\alpha-i}^{\,q^i}\bigr)_{i,\alpha}
   =\bigl(\vartheta_\nu^{q^i}\bigr)_{i,\nu}
      \bigl((\vartheta'_\nu)^{q^{j_\alpha}}\bigr)_{\nu,\alpha}.
\end{equation}
The left Moore matrix is invertible by $F$-independence of the $\vartheta_\nu$. The $\LL$-span of the $\vartheta'_\nu$ has dimension at least $\lceil t'/h\rceil=\lambda_0+1$. The right factor therefore contains a $q^h$-Moore minor on $\lambda_0+1$ elements independent over $\LL$, raised entrywise to $q^{41h+t'}$. Lemma~\ref{lem:roots} over $\LL$ makes this minor nonsingular. Thus the product has rank $\lambda_0+1$ over $E$. Yet $j_\alpha-i\geqslant41h+1$. By \eqref{eq:sparse-tail} only rows $i\equiv r_{\rm rem}\pmod h$ can be nonzero. There are exactly $\lambda_0$ such rows, a contradiction.

Hence $h\mid t'$, so $t=t'+3h<16h$ is a multiple of $h$ and $t\leqslant15h$. Theorem~\ref{thm:observed} gives uniqueness. For $\alpha\in\LL^\times$, $f_\alpha(X)=\alpha^{-1}f(\alpha X)$ has the allowed exponents. Every block space is closed under $\alpha$ and all retained outputs vanish. Hence the correct indices are unchanged. The identity $(Y-f_\alpha)(x)=\alpha^{-1}(Y-f)(\alpha x)$ gives equal error ranks. By uniqueness $f_\alpha=f$ on the basis $\beta$, hence on $E$. Thus $f$ is $\LL$-linear. The common completion in the proof of Theorem~\ref{thm:minimax}(\ref{min:v}) attains $16h$.
\end{IEEEproof}

For $T_+=\Rad{4}+1$, $\eta_+=2T_+-31h$ is one for odd $h$ and two for even $h$. By \eqref{eq:kernel-bounds}, $\Rad{m}=\Rad{4}$ for $4\leqslant m<L_{\eta_+}$, in particular through $3N_{\eta_+}$. No family contained in $W$ covers $T_+$. The bound $3Q+4$ gives $3q^{50}+4$ at $(h,T)=(1,16)$ and $3q^{200}+4$ at $(2,32)$. At $q=2,h=1,T=16$, $3Q+4$, $1+3N_1$ and $L_1$ are $3\,377\,699\,720\,527\,876$, $3\,378\,070\,206\,682\,504$ and $3\,378\,112\,087\,726\,070$, respectively.

For $J\subseteq\Ic(c)$ of size $v\leqslant s$ with $\mu_v\geqslant2T-d+1$, the inequality $K+a_J+2(T-a_J)\leqslant n$ also permits full-length projection on $A_J$. Shortening saves $vR$ in both length and dimension but requires correct restrictions. For instance, if $\Ic(c)=\{3,4,5\}$, then $U=A_1\subseteq A_{\{3,4,5\}}$ even though $\widehat c_1\ne c|_{\Gamma_1}$.

\section{Number of decoding calls and online time}\label{sec:matched}
Each input $(y,c)\in\pairset$ has a unique candidate by Theorem~\ref{thm:observed}. We compare full-length projections and single-block shortenings separately.

An order $\mathbf o$ is a finite sequence in $\mathcal K$ or in $P$, respectively. Each step costs one call since $s=6$ and $a_{\{i\}}=2h$. Projection recovers $c$ exactly under \eqref{eq:one-projection}. Shortening recovers $c$ exactly for $i\in\Ic(c)$ by Theorem~\ref{thm:trials}. Only a verified output of a successful call can be returned. The decoder stops at the first acceptance.

An order covers a set of pairs if it succeeds on each pair. On such a pair $\ncalls(\mathbf o;y,c)$ is the index of the first success.

\subsection{Optimality under adaptive choice of projections}
The input is fixed before the decoder draws private randomness. The first choice uses only $C,\RR_0,H,T$ and this randomness. After a failed projection, later kernels may depend on the entire $y$ and all previous results. For shortening only a failure symbol is available for subsequent choices. We require recovery with probability one on every input. With $N$ the number of calls up to acceptance, the cost is $\max_{(y,c)\in\pairset}\mathbb E[N\mid y,c]$.

For projection, $\kappa$ denotes the dimension of the first kernel. We allow the constraints $\Pr\{\kappa\geqslant4h\}\leqslant\delta_{\rm prob}$ and $\mathbb E\kappa\leqslant\bar\kappa$ for real $0\leqslant\delta_{\rm prob}\leqslant1$ and $\bar\kappa\geqslant2h$.
\begin{theorem}\label{thm:random}
For full-length projection the minimum worst-case count is two for deterministic strategies. The minimum worst-case expected count under the first-kernel constraints is
\begin{equation}\label{eq:dimension-trade}
 \max\left\{\frac54,\ \frac75-\frac{\delta_{\rm prob}}{5},\
                    \frac85-\frac{\bar\kappa}{10h}\right\}.
\end{equation}
These optima hold for both adaptive and preselected projections. Every strategy of cost $5/4$ starts uniformly on $U,B_{12},B_{13},B_{23}$, so $\mathbb E\kappa=7h/2$. With only a common dimension cap, the optimum is $7/5$ for caps in $[2h,4h)$ and $5/4$ for caps at least $4h$. Coverage is impossible below $2h$. For single-block shortening with failure-only feedback the deterministic and randomized optima are four and $7/4$, respectively.
\end{theorem}
\begin{IEEEproof}
\emph{Kernels covering three error spaces.}
For a fixed permutation $\sigma$ of $\{1,2,3\}$, the first three spaces are $\Err^\sigma_1,\Err^\sigma_2,\Err^\sigma_3$ from the proof of Theorem~\ref{thm:minimax}(\ref{min:ii}). For the fourth space $\widetilde{\Err}^\sigma_4$ the construction for $V_4$ uses $(\xi_7,\xi_8)$ in place of $(\xi_1,\xi_2)$. The four images modulo $W$ now form a direct sum. The pairwise intersections are $U$ among the first three and $\LL\zeta_0+\LL\zeta_i$ with the fourth. The sum bound $\sum_{i=1}^4 g_B(\Err^\sigma_i)\leqslant6h$ in that proof applies with $\widetilde{\Err}^\sigma_4$ in place of $\Err^\sigma_4$. Hence no kernel covers all four.

If $B$ covers two of these spaces $V,V'$, then $4h\leqslant g_B(V)+g_B(V')\leqslant2\dim(B\cap V\cap V')\leqslant4h$. Hence $B$ contains $V\cap V'$. Covering three forces $B$ to contain the sum $B_{\cap}$ of their pairwise intersections, namely $U$ for the first three or $B_{ij}$ for $\Err^\sigma_i,\Err^\sigma_j,\widetilde{\Err}^\sigma_4$. In either case $g_{B_{\cap}}(V)=2h$ for each of the three spaces $V$.

The three images modulo $B_{\cap}$ form a direct sum. Reducing a relation modulo $W$ first forces each summand into $W$. There the images are the three independent directions $\LL\zeta_i$ modulo $U$, or only $\widetilde{\Err}^\sigma_4$ contributes modulo $B_{ij}$. For $\kappa_+=\dim(B/B_{\cap})$, each image meets $B/B_{\cap}$ in dimension $\dim(B\cap V)-\dim(B_{\cap}\cap V)\geqslant \kappa_+/2$ since $g_B(V)\geqslant2h$. Summing gives $3\kappa_+/2\leqslant \kappa_+$, so $B=B_{\cap}$.

\emph{Lower bounds.}
If $F_1$ is first-call failure, then $N\geqslant1+\mathbf1_{F_1}$ almost surely on every input. This inequality allows arbitrary feedback after a failed projection. A deterministic first kernel misses some input, and $(U,A_3)$ suffices by Theorem~\ref{thm:minimax}(\ref{min:ii}). For randomization, the first kernel has the same law on all four inputs. With equal weights its mean failure probability is at least $1/4$. This proves the $5/4$ bound. Equality requires each kernel of positive probability to miss exactly one input and each input to be missed with probability $1/4$. The characterization above forces the uniform law on the four stated kernels.

For the same four inputs we use weights $(1,1,1,2)/5$. For $\dim B<2h$, $g_B\leqslant \dim B$ precludes coverage. For $2h\leqslant \dim B<4h$ the total covered weight is at most $3/5$ since covering the fourth and two others forces $B_{ij}$. For larger $\dim B$ it is at most $4/5$. Thus the weight is bounded by both $\frac35+\frac15\mathbf1_{\{\dim B\geqslant4h\}}$ and $\frac25+\frac{\dim B}{10h}$.

Averaging over the first kernel and subtracting the resulting bounds from two gives $7/5-\delta_{\rm prob}/5$ and $8/5-\bar\kappa/(10h)$ as lower bounds on the maximum expected cost.

\emph{Achievability.}
Uniform choice among $U,B_{12},B_{13},B_{23}$ covers each minimal space with probability $3/4$. Only $V_4$ is missed by $U$ and only $V_\nu$ by $B_{ij}$ for $\{\nu\}=\{1,2,3\}\setminus\{i,j\}$. A second distribution assigns probability $2/5$ to $U$ and $1/5$ to each $\LL\zeta_0+\LL\zeta_i$ for $1\leqslant i\leqslant3$. Each such $2h$-space covers $V_i,V_4$, giving success probability $3/5$ on each minimal space. The second kernel is $A_3$ after $U$ and $U$ otherwise. Each pair covers all four spaces.

The decoder uses the uniform strategy with probability $\alpha_{\rm mix}=\min\left\{1,\frac{4\delta_{\rm prob}}{3},\frac{2(\bar\kappa-2h)}{3h}\right\}$ and the other strategy otherwise. The probability of dimension $4h$ is $3\alpha_{\rm mix}/4$ and the mean first dimension is $2h+3h\alpha_{\rm mix}/2$. The worst expected cost is at most $7/5-3\alpha_{\rm mix}/20$, equal to~\eqref{eq:dimension-trade}. The two unmixed strategies give the stated results under a common dimension bound. Both strategies preselect two kernels.

\emph{Single-block shortening.}
For almost every fixed random seed the strategy succeeds on all inputs, since the input set is finite. Along consecutive failures the seed determines one order. Every triple occurs by Theorem~\ref{thm:minimax}(\ref{min:iii}), so no sequence of three indices covers all inputs. Four distinct indices suffice. Deleting repetitions cannot delay success. For four distinct indices, $\binom{6-j}{2}$ triples first succeed at $j$, giving average $(10+2\cdot6+3\cdot3+4)/20=7/4$. Averaging over the seed gives the lower bound. A uniform permutation attains $7/4$ on each triple by symmetry. Further agreements can only reduce the cost.
\end{IEEEproof}

The length, dimension and radius, in units of $h$, are $(66,40,13)$ or $(66,42,12)$ for the two types of projection in the proof, and $(60,34,13)$ for single-block shortening.

Failure of $U$ forces $\Ic(c)=\{3,5,6\}$, the sole triple without $U\subseteq A_J$. Shortening there gives the known $4h$-space $V_4$. With projected dimension $38h-18h+4h=24h$ and radius $11h$, any $46h$ of the remaining $48h$ positions suffice before full verification.

\subsection{Minimum number of calls on thirty inputs}\label{app:solve-count}
The set $\mathcal W_{10}$ consists of the ten pairs with spaces $\Err_{i,j},\Err_*$ in the proof of Theorem~\ref{thm:minimax}(\ref{min:ii}). For each triple $J$, $\mathcal J_{20}$ includes one arbitrary $(y,c)\in\pairset$ with $t=15h$, $\Ic(c)=J$ and error space $\Err(J)$. The thirty positions count separately even if the sets overlap.

\begin{corollary}\label{cor:batch}
On these thirty positions, with one order restarted on each input, the minimum total number of projection calls is
\begin{equation}\label{eq:batch-count}
          31+\mathbf 1_{\{U\not\subseteq\Err(\{3,5,6\})\}}.
\end{equation}
The unique optimal first kernel is $U$, and $(U,A_3)$ attains the minimum. Both totals occur. Table~\ref{tab:matched-projection} uses inputs giving 31. The minimum for single-block shortening is 46.
\end{corollary}
\begin{IEEEproof}
At rank $15h$ a $2h$-dimensional kernel succeeds exactly when the error space contains it. Thus $U$ covers the first nine inputs of $\mathcal W_{10}$ and all triples except possibly $\{3,5,6\}$. Since $\Err_*\cap W=V_4$, input ten fails for $U$. Both exceptional error spaces contain $A_3$, giving the upper bound.

The triples $(\Err_{i,\sigma(i)})_{i=1}^3$ for $\sigma\in\{\mathrm{id},(123),(132)\}$ partition the first nine positions. By the three-space argument in Theorem~\ref{thm:random}, only $U$ covers all members of any one triple. Each first kernel other than $U$ therefore fails on at least three distinct inputs. Even with adaptive later choices it costs at least $30+3=33$ calls. For $U$, each exception above requires a second call. This proves \eqref{eq:batch-count} and uniqueness. The same bound holds in expectation for a common first-kernel law by averaging. Equality requires $U$ almost surely.

For the pair used in Table~\ref{tab:matched-projection} at $J=\{3,5,6\}$, subtracting the error on block 1 from that on block 4 cancels $\xi_1\xb$. The first $h$ differences span $\LL\zeta_4$, and block 3 supplies $\LL\zeta_0$. Thus $U\subseteq\Err(\{3,5,6\})$. Input ten of $\mathcal W_{10}$ has the same correct indices. Changing one of its unobserved zero errors to a nonzero element of $\Err_*$ preserves the error space and gives a distinct input for this triple. The minimum is then 32.

On $\mathcal J_{20}$ shortening needs at least 35 calls. Four distinct initial indices attain 35 by the count in Theorem~\ref{thm:random}. In $\mathcal W_{10}$ the sets $\{1,2,3,4\}$, $\{1,2,5\}$ and $\{1,2,6\}$ occur three times each and $\{3,5,6\}$ once. Only indices 1 and 2 cover nine inputs. None covers ten. Eleven calls on $\mathcal W_{10}$ require 1 or 2 first and then 3, 5 or 6. Any two further distinct unused indices complete an order attaining 46.
\end{IEEEproof}

Among $360$ ordered selections of four distinct indices, $2\cdot3\cdot4\cdot3=72$ attain 46. The median is 51 and the maximum 61. We timed $(1,3,5,6)$ and $(5,6,4,3)$ (54 calls, eight extra on $\mathcal W_{10}$). Shortening after failure of $U$ takes 31 calls and was not timed.

Each batch consists of the 30 distinct inputs constructed at one $(q,h)$ in $\{(2,1),(2,2),(2,4),(2,5),(3,1)\}$. The measured $\mathcal J_{20}$ uses Theorem~\ref{thm:minimax}(\ref{min:iii}) with extra errors independent modulo $G+\xi_1G$. Tables~\ref{tab:matched-projection} and~\ref{tab:branch-times} pair $\PR=(U,A_3)$ and $\SH=(1,3,5,6)$ by batch and input position.

All six methods shared one Gabidulin decoder. After one warm-up per method, three passes shuffled the inputs and the methods within each input, preserving internal orders. One method execution on one input is a run. The two orders account for $5\cdot30\cdot3\cdot2=900$ runs. Call totals are per pass and identical across passes.

A monotonic clock measures online time from method entry to return. This includes evaluation, all calls and any left division, reconstruction and verification. Tests check membership, agreement count, rank and, for shortening, agreement on the selected block. Code and input construction, local outputs, polynomials, evaluation points and warm-up precede timing. Truth comparison and logging follow it (Section~\ref{Full-app:boundary}).

At input $j$ and pass $w$, order $\mathbf o$ takes $\tim_{j,w}(\mathbf o)$ milliseconds. Table~\ref{tab:matched-projection} gives the mean $\overline{\tim}(\mathbf o)=\frac1{30}\sum_{j=1}^{30}\overline{\tim}_j(\mathbf o)$ and median (mean of ordered values 15 and 16) of $\overline{\tim}_j(\mathbf o)=\frac13\sum_{w=1}^3\tim_{j,w}(\mathbf o)$. Savings equal $100(1-\overline{\tim}(\PR)/\overline{\tim}(\SH))\%$ before rounding. Table~\ref{tab:branch-times} gives the two subset means.

Counts at one through four calls were $(29,1,0,0)$ for $\PR$ and $(19,7,3,1)$ for $\SH$, totaling 31 and 46 per batch. Shortening saves $6h$ in length and dimension per call.

\begin{table}[!htbp]
\centering\small
\caption{Mean online time in milliseconds for each input set. The means agree at weight $\varpi_*$ on $\mathcal J_{20}$ under uniform sampling within each set.}\label{tab:branch-times}
\begin{tabular}{@{}rrccccc@{}}\toprule
 & & \multicolumn{2}{c}{$\mathcal W_{10}$} & \multicolumn{2}{c}{$\mathcal J_{20}$} & Threshold\\
\cmidrule(lr){3-4}\cmidrule(lr){5-6}
$q$ & $h$ & $\PR$ & $\SH$ & $\PR$ & $\SH$ & $\varpi_*$\\\midrule
2 & 1 & 1.904 & 1.664 & 1.771 & 2.434 & 26.6\%\\
2 & 2 & 8.045 & 6.920 & 7.566 & 10.057 & 31.1\%\\
2 & 4 & 16.705 & 14.232 & 15.575 & 20.967 & 31.4\%\\
2 & 5 & 60.728 & 51.533 & 56.857 & 73.531 & 35.5\%\\
3 & 1 & 107.419 & 92.728 & 100.934 & 130.222 & 33.4\%\\
\bottomrule\end{tabular}
\end{table}

On $\mathcal W_{10}$ both used eleven calls and shortening saved $12.6$--$15.1\%$ relative to projection. On $\mathcal J_{20}$ projection used 20 calls against 35 and saved $22.5$--$27.2\%$ relative to shortening. Of the 150 input pairs, shortening was faster on all 95 with one call each and all five with two each. Projection was faster on the other 50, using one call against two, three or four on 30, 15 and five inputs, respectively.

For $D=\mathcal W_{10},\mathcal J_{20}$, $\Delta_D$ denotes the mean time for $\SH$ minus that for $\PR$. At probability $\varpi$ on $\mathcal J_{20}$ and $1-\varpi$ on $\mathcal W_{10}$, uniform within each set, projection has lower mean time exactly when $(1-\varpi)\Delta_{\mathcal W_{10}}+\varpi\Delta_{\mathcal J_{20}}>0$, or $\varpi>\varpi_*=-\Delta_{\mathcal W_{10}}/(\Delta_{\mathcal J_{20}}-\Delta_{\mathcal W_{10}})$. The thresholds $26.6$--$35.5\%$ favor projection at $2/3$ and shortening at $1/5$. With equal input weights, removing any one input and all its runs leaves mean savings above $8\%$ in each batch (Section~\ref{Full-app:boundary}). The fastest of the 72 orders minimizing calls remains unknown.

For pairs in $\pairset$ with $\Ic(c)$ uniform on triples, only $\{3,5,6\}$ can require a second projection in $\PR$. Its expected count is at most $21/20$ regardless of the conditional law. Every order of four distinct shortening indices averages $7/4$.

A different distribution takes the error uniformly among all vectors of rank 15 at $(q,h)=(2,1)$, without conditioning on $\RR_0$ or the number of correct outputs. The probability of at least three correct local decodings on the six blocks is then below $3.60\cdot10^{-45}$ (Section~\ref{Full-app:boundary}).

\section*{Conclusion}
Pairwise residual intersections determine a sharp uniform radius under Theorem~\ref{thm:sharp-observed}. For the fixed observation \eqref{eq:record}, a wrong output can still supply a useful kernel. At $15h$, two projections suffice and adaptation after failure cannot improve the optimum. Four preselected kernels recover complete lists through $\Rad{4}$. For $\Rad{4}<T\leqslant16h$, every minimum cover uses three distinct kernel classes. Their separate contributions give the factor three in \eqref{eq:leading-term}.

For $\LL$-linear completions the first ambiguity occurs at $16h$. Its unrestricted value for $h>1$ and the adaptive cost of complete list decoding above $\Rad{4}$ remain open.

\section*{Acknowledgment}
The authors used ChatGPT for drafting, proof development and checks, literature review, data analysis and code preparation, including work on the projection bounds and counterexamples. The authors take responsibility for the results and their interpretation.


\end{document}